\documentclass[12pt]{article}
\usepackage{caption, amssymb, amsmath}
\usepackage[dvipsnames]{xcolor}
\usepackage{color, colortbl}
\usepackage{bm}
\usepackage{graphicx}
\usepackage{multicol,multirow}
\usepackage{float}
\usepackage{fontspec}

\usepackage{hyperref}
\usepackage{makecell}
\usepackage{geometry}
\usepackage{longtable}
\usepackage{booktabs}
\usepackage{array}
\usepackage{ragged2e}
\usepackage[table]{xcolor}
\usepackage{placeins}
\usepackage{subcaption}
\usepackage{postnotes}
\usepackage{ulem}
\usepackage[title]{appendix}

\usepackage{setspace}
 
\usepackage[authoryear]{natbib}
\usepackage[affil-it]{authblk}

\makeatletter

\definecolor{lightblue1}{RGB}{191,239,255}
\definecolor{rowblue}{RGB}{255,255,255}
\definecolor{rowpink}{RGB}{235,245,250}
\definecolor{headerfill}{RGB}{242,242,242}

\makeatother

\newif\ifanonymous

\newcommand{\citeapp}[2][]{%
  \ifanonymous\citep[#1]{chao2026childlabor_app_anon}%
  \else\citep[#1]{chao2026childlabor_app}\fi}
  
\newcommand{\citecld}[2][]{%
  \ifanonymous\citep[#1]{child_labor_site_anon}%
  \else\citep[#1]{child_labor_site}\fi}
  
\anonymousfalse

\title{\textsc{\textbf{Reassessing the Measurement of Child Labor: Trends Across World Regions, 2000--2025}}}

\date{\today} 

\ifanonymous
    \author{\textsc{Anonymised manuscript for PDR submission}}
\else
    \author[1]{\textsc{Fengqing Chao}\thanks{Corresponding author (CF); Email: \href{mailto:chaofengqing@cuhk.edu.cn}{\texttt{chaofengqing@cuhk.edu.cn}}}}
    \author[2]{\textsc{Estelle Laurière}}
    \author[1]{\textsc{Weichu Zhao}}
    \author[1]{\textsc{Yichang Shi}}
    \author[2]{\textsc{Andrea Verhulst-Georgoulis}\thanks{Corresponding author (AV); Email: \href{mailto:andrea.verhulst@ined.fr}{\texttt{andrea.verhulst@ined.fr}}}}
    
    \affil[1]{Computational Social Science Division, School of Humanities and Social Science, The Chinese University of Hong Kong, Shenzhen, Shenzhen, Guangdong, P.R. China\vspace{1em}}
    \affil[2]{INED -- Institut National d'Etudes Démographiques, Aubervilliers, France\vspace{1em}}
\fi

\begin{document}
\pagenumbering{gobble}

\maketitle

\begin{abstract}
Conventional indicators of child labor exclude or understate the burden of household chores and conceal the extent to which children work long hours. To challenge measurement practices, we propose new statistics on child labor that capture the full distribution of weekly hours worked, ranging from 1 to 43 hours or more, for two types of work: household chores and economic work. This study relies on the \ifanonymous\else Child Labour Database developed at the French Institute for Demographic Studies (CLD-INED), \fi which contains estimates from 260 MICS and DHS surveys conducted during 1999--2023 in 125 countries/areas. Results reveal the substantial burden of household chores worldwide and identify after 2007 slowdowns and reversals in progress toward reducing child labor that remain obscured by conventional indicators, particularly among children working long hours. We interpret these findings as consistent with the effects of adverse global economic factors after 2007.
\end{abstract}

\clearpage
\pagenumbering{roman}
\tableofcontents 
\listoftables
\listoffigures
\clearpage

\pagenumbering{arabic}

\section{Introduction}

There is no consensus on what constitutes child labor. Before 2008, \cite{Edmonds2007ChildLabor, edmonds2009} identified a multiplicity of definitions in the empirical literature that considered different kinds of productive activities, age groups, and minimum numbers of hours worked. However, cross-national studies on child labor have tended to exhibit two common features \citep{edmonds2006, fares2007, saadlessler2010, fors2014,thevenon2019, mezacordero2025}. First, they have focused on so-called economic work to the detriment of household chores. By contrast with economic work, household chores entail activities not counted in GDP, such as shopping, cooking, cleaning, washing clothes, and caring for children or older persons. Second, they have used discrete thresholds for hours worked to define child labor (e.g., a minimum of 1 hour per week).

In 2008, the International Labour Organization (ILO) adopted a measurement framework to harmonize the monitoring of child labor worldwide \citep{ICLS2018}. This framework is based on a normative approach that defines which types of work should be forbidden under international law. In the latest global-estimates report, published in collaboration with UNICEF, child labor is defined as ``work that children are too young to perform and/or work that, by its nature, is likely to harm children's health, safety or morals'' \citep[p.~12]{ilo2024}. In this report, the estimated number of children aged 5--17 years involved in child labor worldwide---138 million---refers only to economic activities and is based on specific thresholds of hours worked (e.g., 1 hour per week for ages 5 to 11 years). Therefore, figures published in the recent ILO and UNICEF reports \citep{ilo2020, ilo2024} reflect the same methodological approach adopted in most cross-national studies: they exclude household chores altogether and rely on specific, somewhat arbitrary, thresholds of hours worked.

Conventional approaches to define child labor, discussed with more details in Section~\ref{sec_definition},  fail to capture the full extent of the burden of child labor. First, they ignores or understates the burden imposed by household chores. Research in economic anthropology and feminist economics has, however, shown the centrality of these activities in the everyday lives of children and how harmful they can be for them, in particular for girls \citep{nieuwenhuys1996, nieuwenhuys2005, levison2007, jacquemin2016}. Second, they obscure the heterogeneity of hours worked and hide the extent to which children work long hours on a weekly basis.

To challenge measurement practices, we present new statistics on both household chores and economic work based on the entire distribution of weekly hours worked, ranging from 1 to 43 hours or more. We made these statistics publicly available through the \ifanonymous\else Child Labour Database developed at the French Institute for Demographic Studies, \fi \citecld~, which is described in Section~\ref{sec_data_and_method} along with our measurement approach. The newly proposed statistics advance our knowledge of regional- and national-level child labor prevalence, trends, and disparities between 2000 and 2025 among children aged 5--14 years of both sexes by revealing patterns and time trends that remain invisible to conventional indicators. In Section~\ref{sec_results}, we first document the extent of household chores and economic work across world regions. Second, by revealing the full distribution of hours worked by type of work, we show the extent to which children work long hours. Third, this distributional approach uncovers substantial variations in time trends depending on the number of hours worked per week. In doing so, it also reveals stalls and reversals after 2007 in the progress toward reducing the burden of child labor, in particular for children working long hours. Finally, we interpret the identified patterns and time trends and offer potential explanations in Section~\ref{sec_discussion}. 

By providing a fuller picture of child labor than conventional indicators, the new statistics developed in this study can better inform public policies aimed at identifying vulnerable children. They also provide a strong empirical foundation for cross-national studies seeking to understand the causes and consequences of child labor by offering indicators that  more accurately reflect the extent of the phenomenon, including household chores.

\section{Reassessing the definition of child labor}\label{sec_definition}

\subsection{Conventional definitions of child labor}

In ILO and UNICEF reports, children engaged in child labor are a subcategory of children in employment, that is, they are children who perform economic activities included in GDP measurement under the United Nations System of National Accounts (UNSNA) \citep{ilo2020, ilo2024}. Among these children, child labor is defined primarily based on two criteria: age and hours worked. Economic activities are considered child labor for children aged 5--11 when they exceed one hour per week, for those aged 12--14 when they exceed 14 hours per week, and for those aged 15--17 when they exceed 43 hours per week. Beyond these thresholds, economic activities are considered child labor under the ILO measurement framework.

The ILO measurement framework also distinguishes unpaid household services, commonly referred to as household chores, and recognizes the possibility of classifying them as child labor under the category of hazardous unpaid household services when performed for excessive hours \citep{ICLS2018}. In practice, however, household chores have been treated as an optional component but are currently excluded from ILO and UNICEF's global estimates of child labor \citep{ilo2020, ilo2024}. This is despite the availability of data on household chores, the collection of which has been fostered by these two international institutions.

Nonetheless, the concept of hazardous unpaid household services was included in the Sustainable Development Goal (SDG) framework under target 8.7, which aims to end child labor in all its forms by 2025 \citep{UNsdg2015}. The SDG framework first includes an economic indicator of child labor using the same age groups and hour thresholds as the ILO. However, following an earlier UNICEF approach, it also introduces a second indicator that adds children aged 5--14 years who perform household chores for more than 21 hours per week to those engaged in economic activities. Therefore, the second indicator introduces a substantial distinction between economic work and household chores, assigning considerably greater weight to the former.

Cross-national research aiming to study the macro-determinants of child labor tends to rely directly on the ILO framework or to use similar indicators, that is, indicators focused on economic work and using discrete minimum hour thresholds (e.g., 1 hour per week for the age group 7--14 years) \citep{edmonds2006, fares2007, saadlessler2010, fors2014,thevenon2019, mezacordero2025}. One exception is the article by \cite{putnick2016}, which included household chores in the analysis but used the then UNICEF threshold of a minimum of 28 hours per week.

\subsection{The limitations of conventional definitions}

Τhe main issue with conventional indicators stems from the fact that they rely on \textit{a priori} assumptions about what is harmful and what is suitable. However, this choice is not neutral.

Research in anthropology, notably within the framework of ``child-centered research,'' has shown that household chores can be as detrimental and exploitative for children as economic work \citep{nieuwenhuys1996, nieuwenhuys2005, jacquemin2016}. This research argues that the demarcation between condemned waged work outside the household and approved socializing and training activities within the realm of the family does not reflect the reality of most working children, but rather reflects a Western romanticized conception of childhood. In most parts of the world, children are embedded in a web of intergenerational interdependence constituted by duties and debts to older generations. In that context, anthropologists have shown that what is commonly viewed positively as intergenerational reciprocity within families is often characterized by unequal relationships and sometimes ``pure exploitation'' \citep{jacquemin2016}.  For this reason, the child-centered approach has emphasized that it is often not possible to partake in intergenerational reciprocity without also partaking in ``negative reciprocity'' \citep{nieuwenhuys2005}.

The neoclassical framework in economics, which focuses on the rational allocation of children's time by families, also implies that when work entails an opportunity cost in terms of other beneficial activities, such as schooling or play, hours spent on household chores cannot be excluded from the analysis \citep{Edmonds2007ChildLabor}. Nonetheless, according to \cite{putnick2016}, waged work outside the home has received the most attention in empirical research.

The demarcation between harmful economic work and suitable household chores is further complicated by the fact that most productive activities classified as economic in the UNSNA, and thus included in the ILO's restricted definition of child labor, occur within the household (e.g., in the family shop or farm) rather than away from home \citep{Edmonds2007ChildLabor, verhulstgeorgoulis2026}. In this context, the unequal treatment of economic work and household chores within SDG target 8.7 appears somewhat arbitrary: a 10-year-old child helping at the family shop for 1 hour per week would be classified as child labor, whereas a child performing household chores for 20 hours per week would not.

The cost associated with conventional indicators is that normative choices regarding the type of work and the hour threshold obscure the burden of children's productive activities. First, these choices exclude or underestimate the burden of household chores. Second, the use of specific thresholds also masks heterogeneity in the distribution of hours worked. As a result, conventional indicators hide the prevalence of vulnerable children working high number of hours per week. For example, two countries with similar prevalence rates for children working more than 1 hour per week can have very different prevalence rates for children working more than 40 hours per week. Therefore, conventional indicators do not capture the intensity of children's work and do not distinguish between countries where children work only a few hours and those where they work substantially longer hours. They may also conceal the fact that trends among children working a few hours may differ from trends among those working many hours. These differences have implications not only for the monitoring of child labor but also for cross-country analyses aiming to study the determinants of child labor.

\subsection{Measuring the full spectrum of child labor}

\begin{figure}[htbp]
\caption[Visualization for definitions of child labor in terms of age-specific hour thresholds, by type of work]{\textbf{Visualization for definitions of child labor in terms of age-specific hour thresholds, by type of work.}}
 \includegraphics[width=\textwidth]{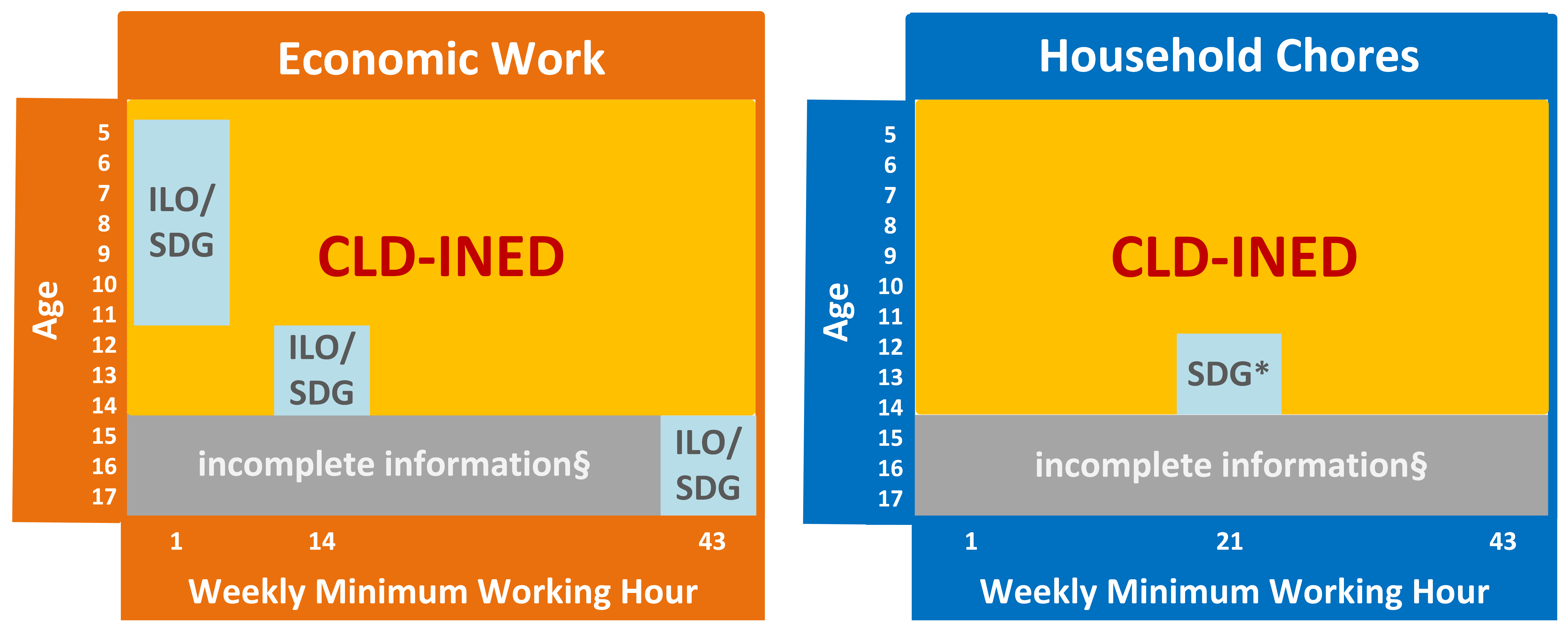}
\caption*{\footnotesize NOTE: *In SDG 8.7, children counted in household chores are combined with those counted in economic activities into a single indicator of child labor. $\S$\ifanonymous\else CLD-INED \fi has information for ages 15--17 after 2013. ILO extrapolates these ages when missing \citep{ilo2024methodology}. For illustration purposes, the horizontal units and positions are approximate.\\
SOURCE: Authors' own illustration based on the \ifanonymous\else CLD-INED \fi Database \citecld~ and ILO/SDG conceptual coverage.}
\label{fig_cl_concept}
\end{figure}

To overcome the limitations associated with conventional indicators, we rely on the \ifanonymous\else CLD-INED \fi Database, which allows us to exploit the full spectrum of activities and hours worked captured by \textit{Multiple Indicator Cluster Surveys} (MICS) and \textit{Demographic and Health Surveys} (DHS). Figure~\ref{fig_cl_concept} summarizes the expansion made possible by the \ifanonymous\else CLD-INED \fi Database beyond the current scope of global estimates published by the ILO and UNICEF, the SDG framework, and existing cross-national studies.

In this article, we focus on children aged 5--14 years, which ensures data comparability across the study period 2000--2025. In MICS and DHS surveys, information for children aged 15--17 years has been collected only since 2013. While the ILO and the SDGs use different hour thresholds for different types of work and age groups, we compute the prevalence of both economic work and household chores among children aged 5--14 years across all minimum thresholds of weekly hours worked, up to 43 hours.

By showing the full range of children's productive activities, we move beyond a normative definition of child labor and avoid determining \textit{a priori} what is harmful and what is suitable. We therefore avoid opposing the terms ``child labor'' and ``child work,'' which are sometimes used to distinguish between harmful and suitable productive activities, and use them interchangeably. We show that this approach is better able to identify the real burden of child labor and monitor vulnerable children.

\section{Data and methods}\label{sec_data_and_method}

In this section, we summarize the main steps of data compilation and methods. We provide the full details of the data and methods, including data preprocessing, quality assessments, full model specifications and documentation, statistical computations, validation exercises, and sensitivity analyses, in the Web Appendix \citeapp[p.~1--5]~.

\subsection{Data}\label{sec_data}
\begin{figure}[H]
\caption[Data availability]{\textbf{Data availability.}}
 \includegraphics[width=\textwidth]{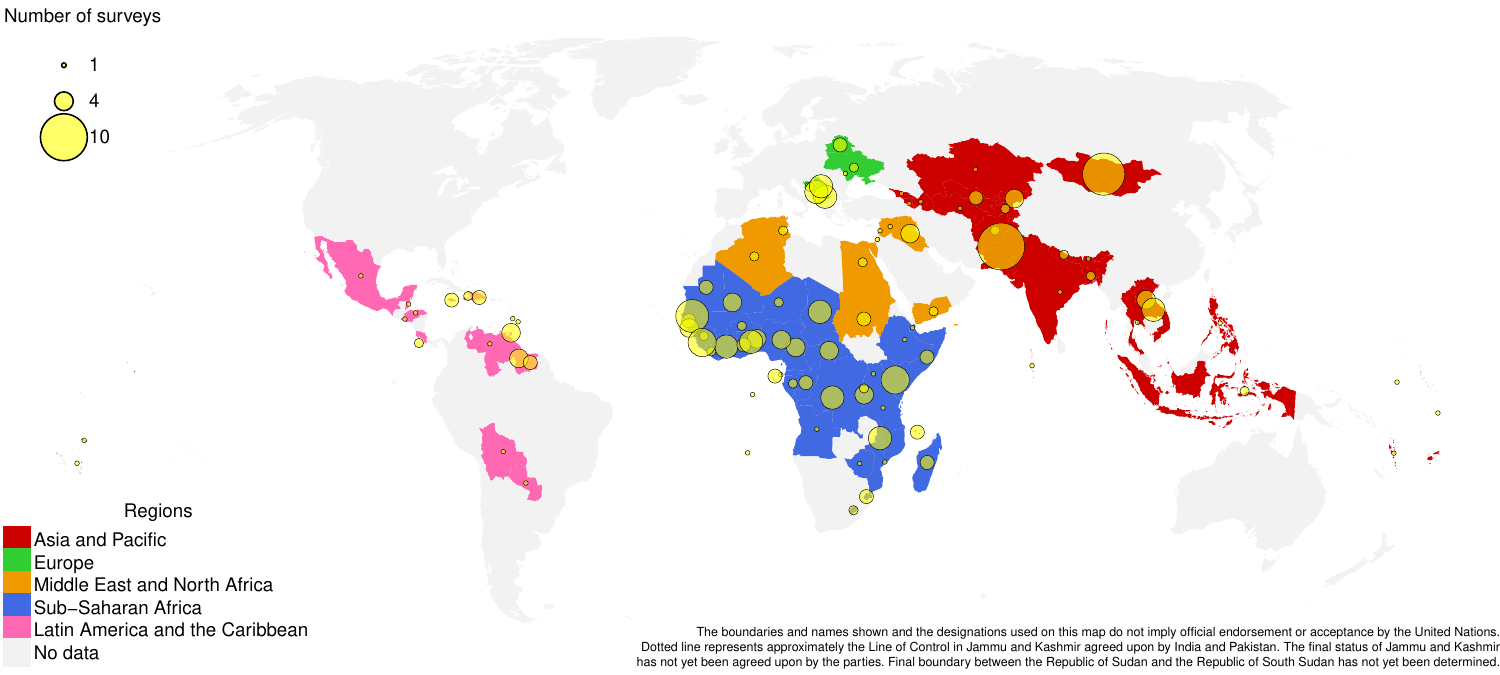}
\caption*{\footnotesize NOTE: Countries are colored according to regions. Circle size is proportional to the number of observations available for each country. This map does not reflect the positions of the institutions to which the authors are affiliated regarding the legal status of any country or territory. The dotted line represents approximately the Line of Control in Jammu and Kashmir agreed upon by India and Pakistan. The final status of Jammu and Kashmir has not yet been agreed upon by the parties. The final boundary between Sudan and South Sudan has not yet been determined. The final status of the Abyei area has not yet been determined.\\
SOURCE: \ifanonymous\else CLD-INED \fi Database \citecld~ based on various datasets from DHS and MICS.}
\label{fig_data_map}
\end{figure}

We developed a new database, \ifanonymous\else Child Labour Database-INED or the CLD-INED \fi \citecld~, which contains observed child labor proportions from MICS and DHS surveys conducted between 1999 and 2023 across 125 countries/areas (Figure~\ref{fig_data_map}). As of October 2026, the database contained information from 260 surveys, with one to ten surveys available per country. For MICS survey rounds 3 through 6, we relied on harmonized variables published by IPUMS International \citep{bolgrien2024ipums, bolgrien2025harmonized}.For round 2, we used directly MICS data. For DHS surveys, we relied on data published both by IPUMS International \citep{boyle2026ipums} and the DHS Program. Data availability by region and subregion is reported in the Web Appendix \citeapp[p.~8--9]~. The data cover nearly 60 percent (57.3 percent) of the child population aged 5--14 in 2024 based on the United Nations World Population Prospects 2024 revision \citep{UNWPP2024}. The same data availability applies across sex, work type, age group, and minimum weekly-hour threshold dimensions.

The main advantage of the MICS surveys on which \ifanonymous\else CLD-INED \fi Database relies is their high degree of standardization: (1) questionnaires within the same round of surveys are nearly identical across countries, and (2) changes across rounds are transparent and well-documented, facilitating cross-country comparisons over time. The DHS program has closely followed the evolution of the MICS questionnaire, resulting in a high degree of comparability between the two types of surveys.

\begin{figure}[H]
\caption[Evolution of MICS questionnaires over time]{\textbf{Evolution of MICS questionnaires over time.}}
\includegraphics[width=\textwidth]{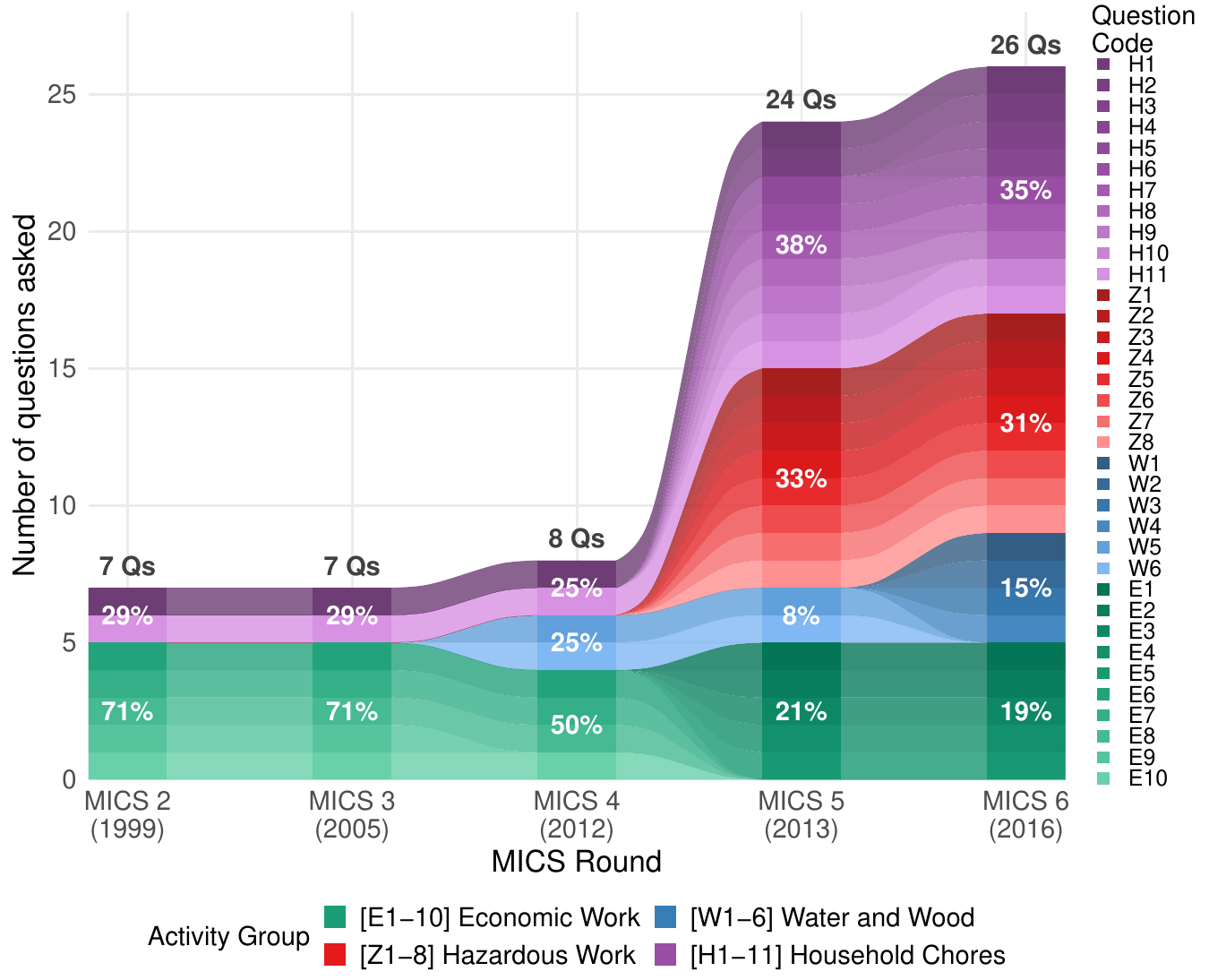}
\caption*{\footnotesize NOTE: Colors differentiate activity groups. Questions asked within each activity group vary by shades of the same color. The percentage is the relative contribution of questions from a group. Detailed questions corresponding to each question code are in Appendix~\ref{app_mics_survey} Table~\ref{tab_question_codes}.\\
SOURCE: Authors' own illustration based on MICS questionnaire rounds 2--6 \citep{unicef_mics2_household_questionnaire,
unicef_mics3_household_questionnaire,
unicef_mics4_household_questionnaire,
unicef_mics5_household_questionnaire,
unicef_mics6_household_questionnaire}.}
\label{fig_survey_evolvment_subcat}
\end{figure}

Figure~\ref{fig_survey_evolvment_subcat} shows the evolution of questions asked in MICS and DHS questionnaires over time during MICS rounds 2--6 
\citep{
unicef_mics2_household_questionnaire,
unicef_mics3_household_questionnaire,
unicef_mics4_household_questionnaire,
unicef_mics5_household_questionnaire,
unicef_mics6_household_questionnaire}, for which data on child labor were collected in a specific module. Detailed questions corresponding to each question code are presented in Appendix~\ref{app_mics_survey} Table~\ref{tab_question_codes}.

The increasing number of questions reflects more detailed breakdowns within economic work and household chores. For example, a specific question on fetching water and collecting wood was added separately starting in 2012 (round 4), whereas in previous rounds, these two activities were combined into a single question on household chores. From 2016 (round 6), these two activities were split into two different questions. While MICS reports and the SDG framework classify fetching water and collecting wood as household chores, the ILO includes them as economic work.

Since 2013 (round 5), the MICS questionnaire has closely followed the model questionnaire developed by the ILO \citep{ilo2022modelquestionnaire}. It includes specific questions on hazardous economic work (e.g., exposure to warm temperatures, chemicals, or smoke) but provides no information on hours worked. Hazardous activities are currently included in the ILO and UNICEF reports irrespective of hours worked, but not in the SDG indicators. We did not include them in this study, as such information is not available for household chores (although the ILO model questionnaire includes specific questions on hazardous household chores, they are not implemented in most surveys). Nonetheless, data on hazardous economic work have been analyzed elsewhere \citep{levison2025hazardous}. 

It should be noted that the ILO measurement framework also considers other \textit{worst forms of child labor}, such as slavery, sexual exploitation, or use of child soldiers \citep{ICLS2018}. However, information on such activities is not collected in standard survey modules and is not included in ILO and UNICEF global estimates of child labor \citep{ilo2020, ilo2024}, nor in the present study.

\subsection{Methods}
The Web Appendix \citeapp~ contains details of the methods, including the full model specification, explanations of each model element, the validation exercise, and sensitivity analyses. The remainder of this section provides an overview of the methods we used and the assumptions relevant to interpreting the estimates.

Using the \ifanonymous\else CLD-INED \fi Database \citecld~, we estimated levels and trends in child labor prevalence over time based on a Bayesian hierarchical time series model. The Bayesian model contains two levels: region\postnote{``Region'' refers to a group of countries/areas based on their geographical locations. This study groups the 125 countries/areas with child labor data into five regions. Countries/areas included in this study under each region are listed in the Web Appendix \citeapp[p.~8--9]~.} and country/area. To obtain regional trends in child labor prevalence, we synthesized all data within each region via the hierarchical structure in the Bayesian model to obtain a smooth, data-driven regional curve. Plots of regional curves with observations are provided in the Web Appendix \citeapp[p.~20--51]~. We then produced national estimates based on country-specific observations while accounting for year-by-year temporal correlation. For periods without data, the national trend borrows information from other countries/areas within the same region and is largely based on the corresponding regional pattern. This ``top-down'' approach allows regional estimation to draw on all available observations from countries/areas in the region, resulting in broader data coverage than is available for any single country/area. Another advantage of this approach is that it improves the national measurement with minimal reliance on opinion or ad hoc assumptions, because the imputed national level, when data is absent, is based on observed regional patterns rather than additional inferences.

More specifically, we modeled the observed child labor proportions on the logit scale as the sum of the true underlying level and a measurement error. The measurement error is modeled as the sum of pre-calculated sampling error and non-sampling error, which is estimated as a model parameter. Sampling errors were calculated using jackknife and bootstrap methods to reflect uncertainty associated with the DHS and MICS sample design; details are provided in the Web Appendix \citeapp[p.~1]~. Meanwhile the non-sampling error reflects uncertainty from non-response, recall bias, data input error, etc., which can be reduced but difficult to eradicate in sampling surveys. It is an essential part of the uncertainty associated with survey data but it is difficult to measure. Hence, instead of pre-calculating it like we did for the sampling error, we consider the non-sampling error as model parameters and estimate it within the Bayesian model.

The true underlying level of child labor prevalence on logit-scale is assumed to be the sum of a regional time trend and a country-specific component. We modeled the regional trend using a second-order random walk to capture potential non-linear trend and allow for flexibility to produce heterogeneous regional profiles. The country-specific component was based on a first-order random walk to capture deviations of national trend from the regional trend when supported by the data. Vague priors are assigned to the variation in these components. Bayesian inference was carried out using integrated nested Laplace approximation \citep{inla}. The model was fitted separately for each age group, sex, work type, and minimum weekly-hour threshold.

We conducted validation exercises to assess predictive performance and model calibration (Web Appendix \citeapp[p.~3--5]~). We left out observations collected after 2018 as a testing set and kept the remaining data as a training set. To evaluate predictive performance, we examined the median error (ME), median absolute error (MAE), and coverage of left-out observations based on the posterior predictive distributions from the training data. The results show close-to-zero MEs and MAEs with conservative prediction intervals, implying good model predication with conservative uncertainty. We also compared the model estimates based on the full database and the training set. The model estimates were close to each other at all selected years, indicating good model calibration.

We conducted sensitivity analyses (Web Appendix \citeapp[p.~3, 6--7]~) by comparing model estimates based on the full database with estimates obtained using two alternative data subsets: countries/areas with at least two observations and national-level observations only. Across the estimates summarized in these comparisons, median differences for both regional and national child labor were close to zero, implying the robustness of the model results against the set of data we use.

To measure the relative rate of change in child labor proportions, we calculated the annual reduction rate (ARR), defined as the ratio of the proportion at period end to that at period start, divided by the period length, on the natural-log scale. A positive ARR indicates a decline in the proportion of children engaged in child labor over the period, whereas a negative ARR indicates an increase; the absolute value indicates the average annual pace of change.

To produce comparable child labor estimates across sex, age, work type, and minimum weekly-hour threshold dimensions, we interpolated and extrapolated missing data by assuming that trends across locations within the same region are similar during the time periods without observed data. Given national imputations are informed by regional data and may rely heavily on them for countries/areas with few observations, we present national results only for countries with two or more data points so that the trends reflect the country-specific information. In short, we preserve information from observations to provide data-driven imputations of child labor proportions with minimal additional assumptions.

\section{Results}\label{sec_results}

\subsection{Regional child labor intensity among household chores and economic work}
\begin{figure}[htbp]
\caption[Child labor proportion by region for total aged 5--14, during 2000--2025, by minimum weekly hours worked]{\textbf{Child labor proportion by region for total aged 5--14, during 2000--2025, by minimum weekly-hour threshold.}}
\begin{center}
\includegraphics[width=0.9\textwidth]{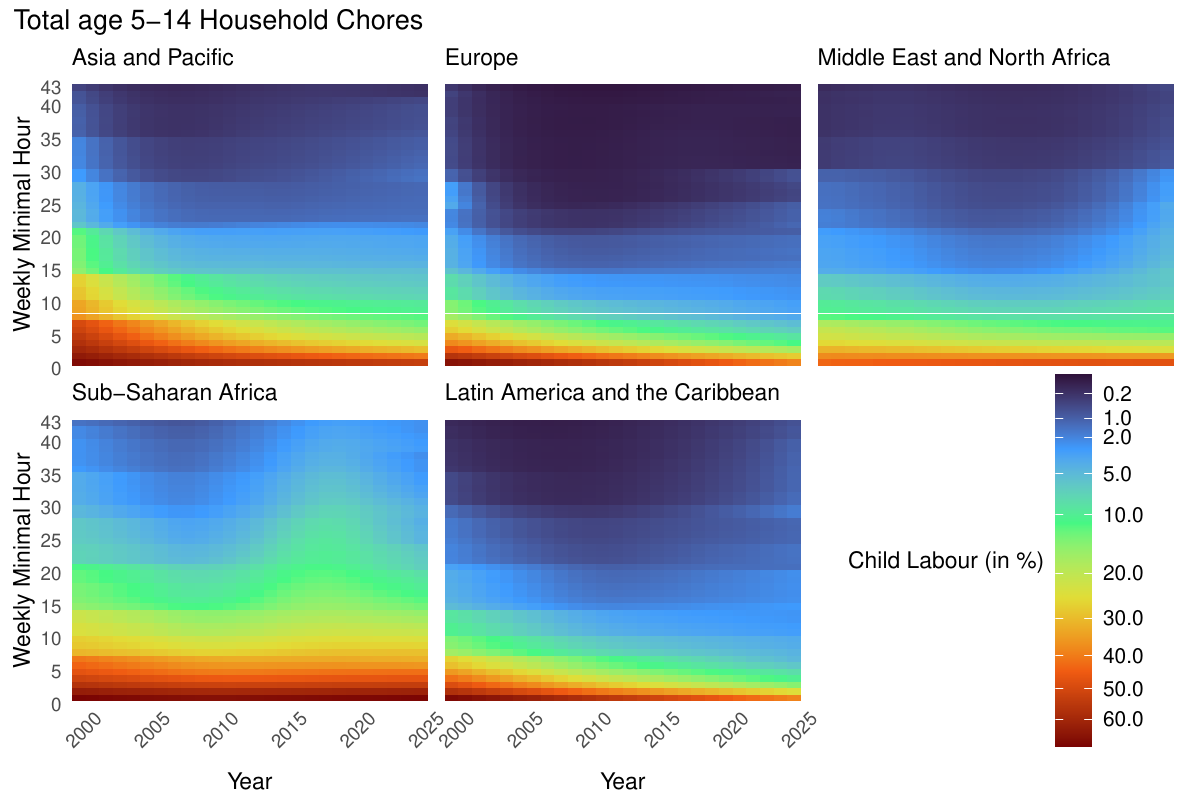}\\
\includegraphics[width=0.9\textwidth]{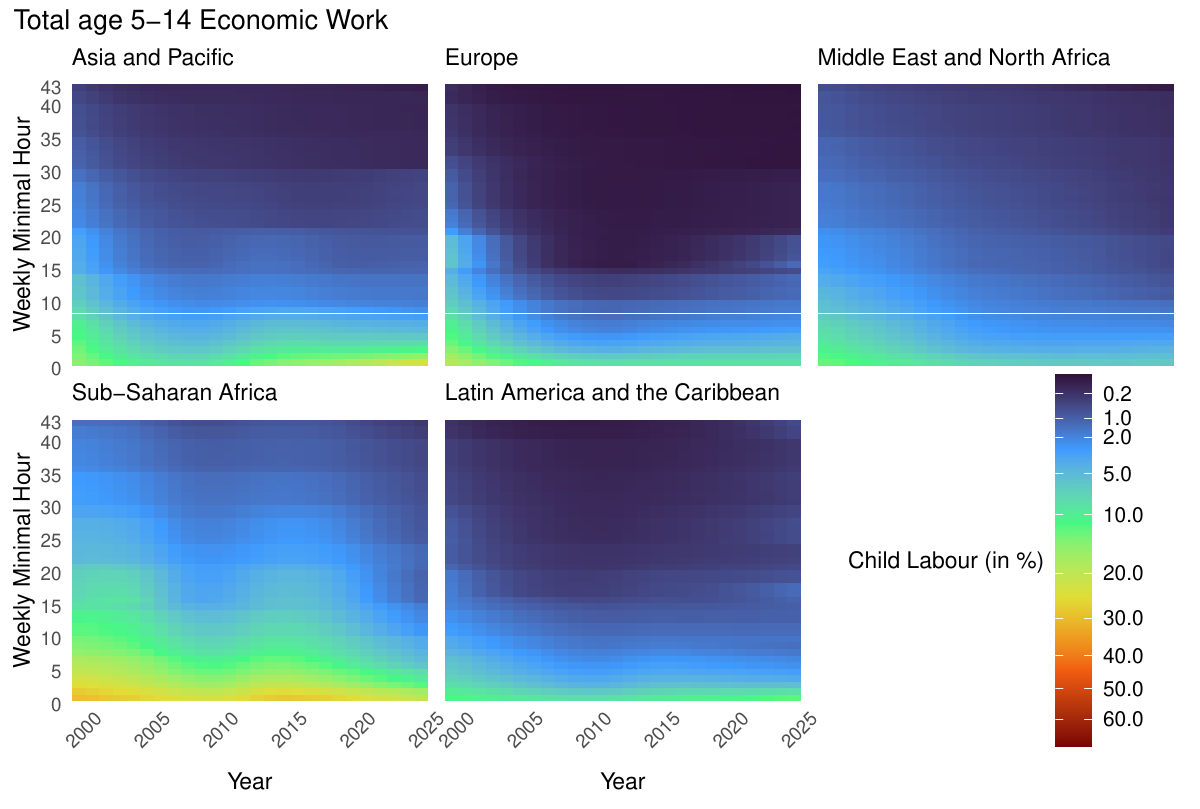}
\end{center}
\caption*{\footnotesize NOTE: To facilitate comparison, the range of the heatmap color scale is identical for all regions and work types.\\
SOURCE: Authors' own computations based on \ifanonymous\else CLD-INED \fi \citecld~.}
\label{fig_heatmap_region_yearbyhour}
\end{figure}

\paragraph{Economic work constitutes only a small portion of child labor compared with household chores}
Child labor in household chores is more prevalent, persistent, and regionally divergent than child labor measured through economic work alone (Figure~\ref{fig_heatmap_region_yearbyhour}). Among children aged 5--14, the prevalence of household chores exceeds that of economic work in every region and in all years at minimum weekly-hour thresholds of 5 hours or less. At lower thresholds between 1 and 10 hours, child labor in household chores is, on average, 3.8 times that in economic work over the entire observation period. At thresholds of 11 hours and above, this relative difference declines only slightly: child labor in economic work is approximately one third of that in household chores. 

The contrast is most pronounced in Sub-Saharan Africa. In 2025, 69.4 percent of children performed at least one hour of household chores per week, whereas 20.2 percent engaged in economic work with the same intensity. While Latin America and the Caribbean shows the smallest contrast in child labor by work type, the difference remains substantial: in 2025, prevalence was 38.9 percent for household chores and 11.9 percent for economic work. In Europe, the prevalence of household chores and economic work is similar to the prevalence observed in Latin America and the Caribbean. However, the high level of child labor observed in Europe reflects primarily a regional subsample of countries located in the Balkans.\postnote{Europe in this study only includes countries/areas from the Balkans and Eastern Europe with DHS and MICS data. Countries/areas included in this study under each region are listed in the Web Appendix \citeapp[p.~8--9]~.}

In most regions, the proportion of children who participate in household chores at relatively high intensity of approximately 10--20 hours per week (corresponding to the green areas in Figure~\ref{fig_heatmap_region_yearbyhour}) is of a similar magnitude to the proportion who engage in low-intensity economic work for fewer than 5 hours per week. Economic work is generally less prevalent and more concentrated at low weekly-hour thresholds. For this type of work, Sub-Saharan Africa remains the highest-prevalence region, with up to 15 percent of children working at least 15 hours per week.

\paragraph{Household chores account for the majority of child labor and display a wide range of regional work-intensity profiles}
Sub-Saharan Africa stands out, because of the persistence of child labor (Figure~\ref{fig_heatmap_region_yearbyhour}): high proportions of children engaged in household chores extend across the entire period 2000--2025 and remain visible across a broad range of weekly-hour thresholds. During the period 2015--2020, at least one in ten children performed household chores for at least 30 hours per week. This is never the case for economic work in any region at thresholds above 15 hours per week. Even at the extreme end of the work intensity (40 hours and above), still 3.9 percent of children in Sub-Saharan Africa performed household chores. There are 15 countries in Sub-Saharan Africa with more than 4 percent of children engaged in household chores at 40 hours and above \ifanonymous
\else
  (see the interactive country figure at \href{https://chaofengqing.github.io/chao_lab/files/surface_country_sexTotal_age_5_14.html}{here} where all country profiles are available):
\fi
Mauritania (11.9\%), Chad (10.4\%), Mali (9.7\%), Burkina Faso (8.8\%), Benin (8.6\%), Togo (7.9\%), Rwanda (7.7\%), Guinea (6.4\%), Côte d'Ivoire (6.1\%), Central African Republic (5.9\%), Burundi (5.7\%), Madagascar (5.1\%), Senegal (4.9\%), Niger (4.7\%), and Cameroon (4.3\%). 

Asia and Pacific is another notable region. Before 2005, it was the only region in which child labor at low work-intensity thresholds (below 15 hours per week) exceeded the corresponding levels in Sub-Saharan Africa. Thereafter, Sub-Saharan Africa had the highest prevalence across the full spectrum of work-intensity thresholds in each year. The top three countries in Asia and Pacific with the highest mean child labor prevalence during 2000--2005 were: Mongolia (31.6\%), Uzbekistan (26.0\%), and Tajikistan (24.6\%). 

\subsection{Regional child labor patterns of change during 2000--2025}
\begin{figure}[htbp]
\caption[Child labor proportion by region, age group 5--14, during 2000--2025, by selected weekly minimum hours worked, by work type]{\textbf{Child labor proportion by region, age group 5--14, during 2000--2025, by selected weekly minimum hours worked, by work type.}}
\includegraphics[width=\textwidth]{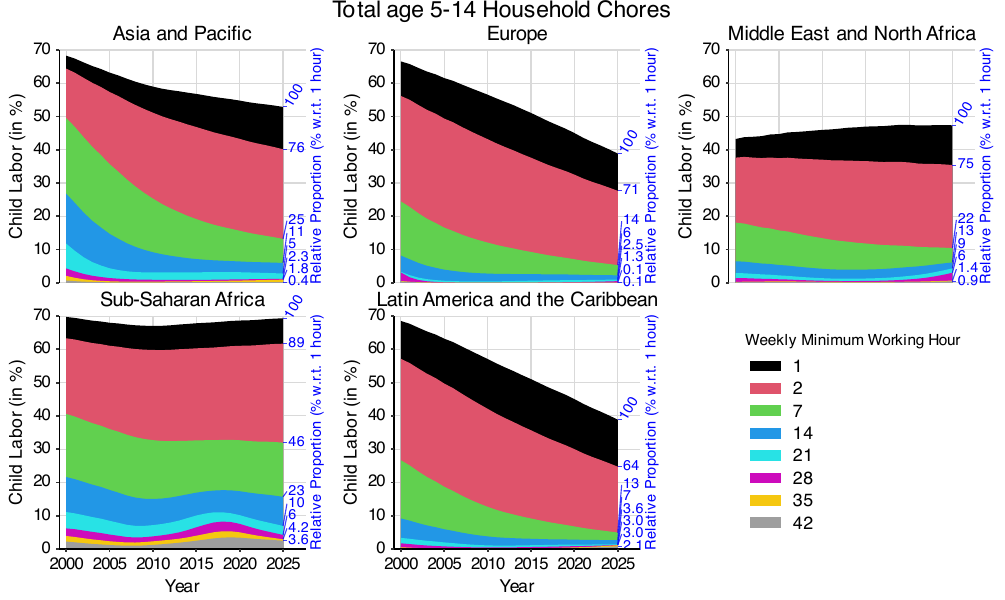}\\
\includegraphics[width=\textwidth]{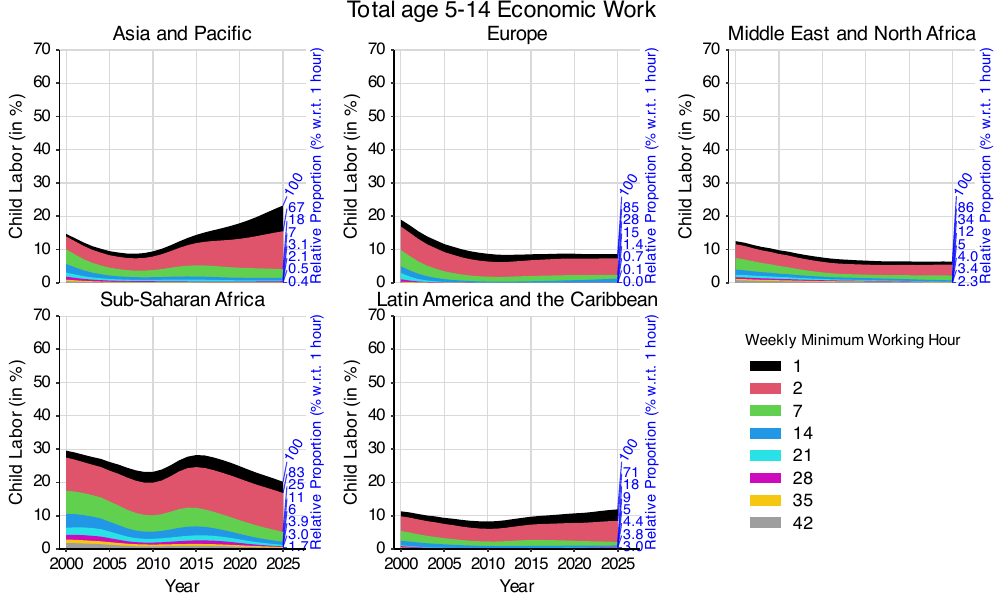}
\caption*{\footnotesize NOTE: To facilitate comparison, the range of all y-axes is identical for all regions and work types. Percentages in blue on the right are the relative contribution of child labor at a given minimum weekly-hour threshold with respect to child labor at the 1-hour threshold in 2025.\\
SOURCE: Authors' own computations based on \ifanonymous\else CLD-INED \fi \citecld~.}
\label{fig_poly_dist_region_byhour}
\end{figure}

\paragraph{Child labor dynamics and complexity are revealed by looking beyond the 1-hour threshold}
Figure~\ref{fig_poly_dist_region_byhour} presents the child labor proportion across selected minimum weekly-hour thresholds, thereby unmasking the distribution of child labor across  work-intensity thresholds rather than considering only the child labor population as a whole, i.e., using the 1-hour threshold to determine whether a child is engaged in child labor. As the threshold rises from 1 to 42 hours per week, one would naturally expect, and as we see in Figure~\ref{fig_poly_dist_region_byhour}, that the proportion of children engaged in either household chores or economic work declines (since children who work at a higher hour threshold are always a subset of those who work at a lower threshold). To our knowledge, this is the first study to reveal and measure the underlying child labor distribution over the entire spectrum of work intensities, and how it varies greatly between work types, across regions, and over time. We show that child labor displays different trends at lower and higher levels of hours worked.

\begin{figure}[htbp]
\centering
\caption[Child labor relative proportion by region, age group 5--14, for selected weekly minimum hours worked, over time]{\textbf{Child labor relative proportion by region, age group 5--14, for selected weekly minimum hours worked, over time.}}
\includegraphics[width=\textwidth]{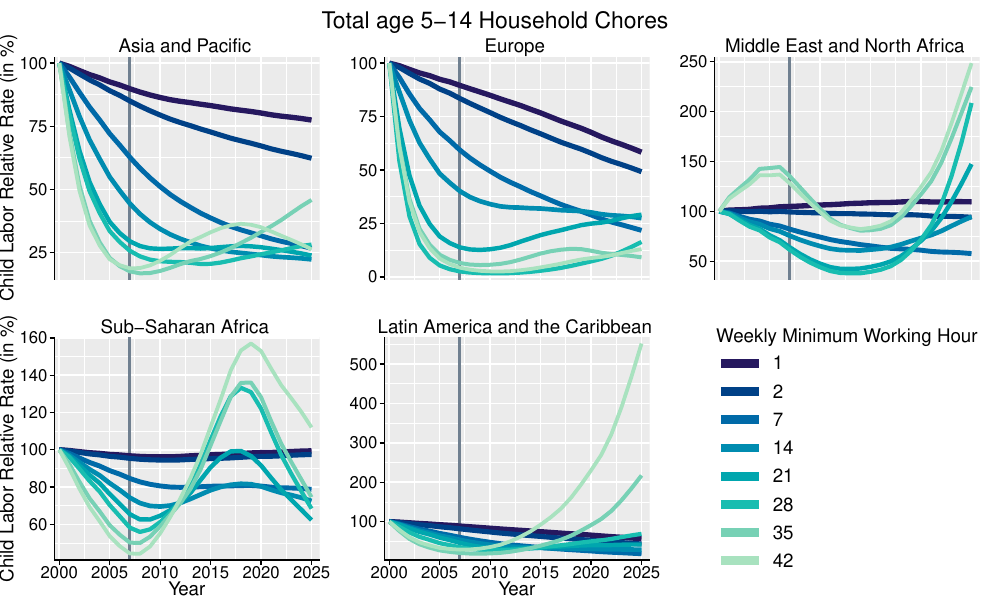}\\
\includegraphics[width=\textwidth]{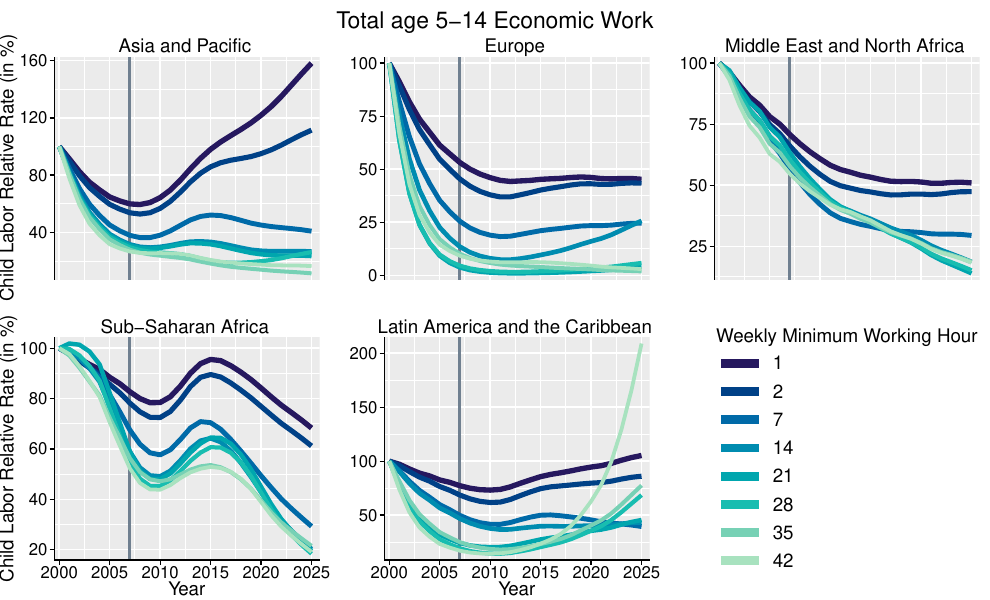}\\
\caption*{\footnotesize NOTE: Child labor proportion in the year 2000 for each minimum weekly-hour threshold is the baseline. The starting point for all relative proportions across selected hour thresholds is 100 percent in 2000.\\ 
SOURCE: Authors' own computations based on \ifanonymous\else CLD-INED \fi \citecld~.}
\label{fig_curve_reladiff_region}
\end{figure}

\paragraph{Sub-Saharan Africa shows atypical trends in both work types}
Household chores prevalence remains almost constant at lower hours since 2000: at around 70 percent for at least 1 hour per week (69.8 percent in 2000 and 69.4 percent in 2025), and around 62 percent for 2 hours and above (63.3 in 2000 and 61.7 in 2025). As the hour threshold goes up, variations become apparent. At thresholds 7 hours and above, the rate declined mildly but visibly from 40.6 to 32.0 percent during 2000--2025. Starting from thresholds of 14 hours and above, a distinctive non-monotonic pattern emerges in Sub-Saharan Africa: an initial decline is followed by a ``humped'' trend. This unique pattern persists up to the very high hours at 42 and above. This pattern is more visible in Figure~\ref{fig_curve_reladiff_region} on a relative scale using each hourly level in 2000 as the baseline. In 2025, 15.7 percent of children aged 5--14 still performed household chores for at least 14 hours per week, 6.9 percent for at least 21 hours, and 4.2 percent for at least 28 hours. 

On the absolute scale, these percentages are much higher than their counterparts in all other regions in 2025. On the relative scale with respect to the entire child labor population (work at least 1 hour) within each region, the relative contribution of child labor at high hours in Sub-Saharan Africa is also much higher than other regions. For instance, among all children engaged in labor (i.e., who work at least 1 hour per week) in the region, 46 percent (the blue number in Figure~\ref{fig_poly_dist_region_byhour}) work at least 7 hours per week, and 21.6 and 11.2 percent work at least 14 and 21 hours per week, respectively. In all other regions, the relative contributions of child labor at 7, 14, and 21 hours are approximately half the corresponding values in Sub-Saharan Africa. 

For economic work in this region, the non-monotonic pattern (decline followed by a ``humped'' shape) is evident right from the start at the 1-hour threshold. This further demonstrates that it is essential to go beyond the 1 hour threshold, because only then can we discover this underlying similarity in child labor trend between the two work types by examining the full work-intensity hour spectrum. This found similarity suggests that roughly the same proportion of children (between 20 and 30 percent) experience this atypical non-monotonic trend in both household chores or economic work. 

\paragraph{Asia and Pacific shows a stronger shift within the child labor intensity distribution than an exit from the child labor population}
Household chores at the 1-hour threshold declined in Asia and Pacific from 68.2 percent in 2000 to 52.9 percent in 2025, corresponding to a 22.4 percent relative decline with respect to the level in 2000 (Figure~\ref{fig_curve_reladiff_region}). However, when we further investigate the patterns of changes at higher hours, we observe steeper declines compared with lower hours: the 2025 rates for thresholds 7 to 42 hours are 22.3--45.9 percent of their corresponding 2000 levels. Hence, the shift within child labor intensity is much stronger than the reduction in the child labor population in Asia and Pacific. 

This internal shifting effect is much stronger for economic work in this region. Although the child labor rate at 1 hour and above increased from 14.7 to 23.3 percent during 2000--2025, the relative contribution from the higher working intensity subpopulation reduced over time (Figure~\ref{fig_poly_dist_region_byhour}). In 2000, 68.5 percent of child labor performed economic work for at least 7 hours per week. This relative contribution went down drastically to 17.7 percent in 2025. That is, fewer than one in five children engaged in economic work in 2025 performed it for at least 7 hours per week in Asia and Pacific. This pattern---an overall increase in the child labor population at the 1-hour threshold, accompanied by an internal shift toward lower working intensity---occurs across the entire spectrum of hour thresholds for both work types in Asia and Pacific. In Europe, the child labor population declined over time at the 1-hour threshold for both household chores and economic work, and work intensity also shifted toward lower hours across all weekly-hour thresholds. This downward shift within the child labor population is also observed in hours below 14 for economic work in the Middle East and North Africa, and Latin America and the Caribbean, and at all hour thresholds for household chores in these two regions.

\begin{figure}[htbp]
\centering
\caption[Child labor annual rate of reduction (ARR) by region, age group 5--14, for selected weekly minimum hours worked, during 2000--2007 and 2007--2025]{\textbf{Child labor annual rate of reduction (ARR) by region, age group 5--14, for selected weekly  minimum hours worked, during 2000--2007 and 2007--2025.}}
\includegraphics[width=\textwidth]{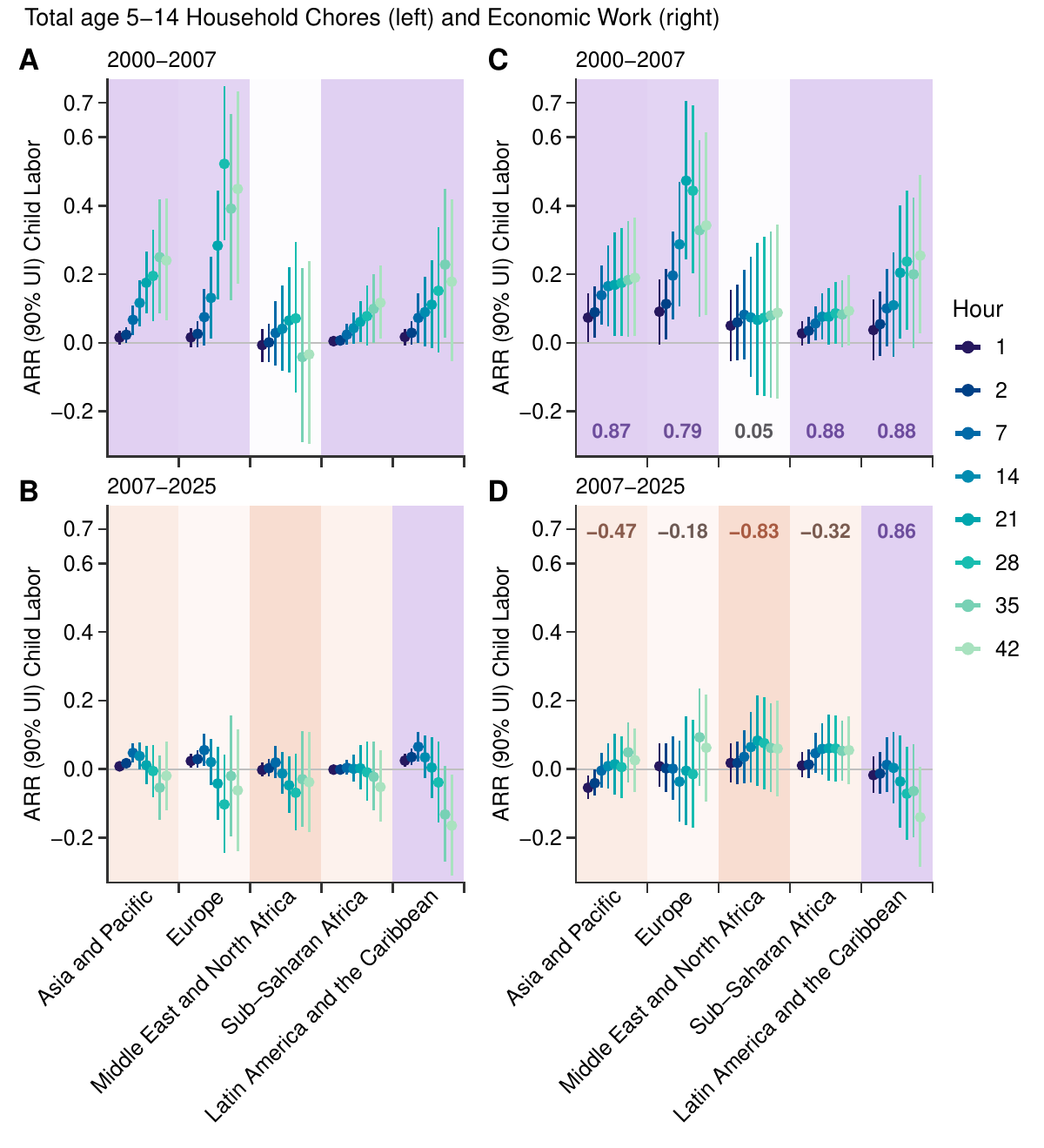}
\caption*{\footnotesize NOTE: To facilitate comparison, the range of all y-axes is identical for all regions, periods, and work types. ARR $=\ln(R_{t_2}/R_{t_1})/(t_1 - t_2)$ where $t_1$ and $t_2$ refer to different years with $t_1$ earlier than $t_2$ and $R_t$ refers to child labor proportion in year $t$. A negative ARR indicates an increase in child labor proportion between $t_1$ and $t_2$. The formula for ARR gives an average annual continuous rate of reduction, which we refer to as annual given the yearly nature of the estimates. Correlation of ARRs between household chores and economic work is reported for each period and region in panel C and D. A darker background per region-period indicates a stronger correlation (closer to -1 or 1). Orange and purple tones refer to negative and positive correlations respectively. Correlations are weighted by ARR uncertainty.\postnote{Correlations are weighted Pearson correlations between household-chore and economic-work ARR estimates across selected weekly-hour thresholds within each region-period. Each threshold is weighted by the inverse of the sum of the two ARR variances, $1/(SE_{\mathrm{chores}}^{2} + SE_{\mathrm{economic}}^{2})$.} ARR=annual rate of reduction.\\ 
SOURCE: Authors' own computations based on \ifanonymous\else CLD-INED \fi  \citecld~.}
\label{fig_seg_arr_region}
\end{figure}

\paragraph{Child labor reductions were more systematic and stronger before 2007 than afterward}
To better measure the change in child labor, we use ARR to summarize the average annual rate of change over a period (Figure~\ref{fig_seg_arr_region}), where a positive ARR means a reduction and a negative ARR refers to an increase in child labor. We identify 2007 as the overall breakpoint because it is the year that maximizes the ARR difference across all regions, work types, and the full spectrum of thresholds from 1 to 43 hours during 2000--2025.\postnote{For a given year $t$, the ARR difference is calculated as the ARR for the period 2000--$t$ minus the ARR for the period $t$--2025. We calculate this difference for each region, work type, and hour threshold, for every year $t \in \{2001, \cdots, 2024\}$.We then compute the average ARR difference across all regions and hour thresholds separately by work type and year $t$. Then we choose the year with the maximum average ARR difference by work type. For household chores, the maximum average ARR difference occurs in 2007, at 15.0 percent. For economic work, the maximum occurs in 2008, at 14.2 percent. However, the corresponding value for 2007 is only marginally lower, at 14.1 percent. Consequently, we choose 2007 as a common break point for both work types to facilitate comparisons.} Potential explanations for 2007 being a specific breakpoint will be addressed in Section~\ref{sec_discussion}.

The pace of decline was faster and more widespread before 2007 compared with afterward, except for very high hours in the Middle East and North Africa. Before 2007, the rate of decline was more systematic, as indicated by positive ARR point estimates. Moreover, as the hour threshold increases, the rate of decline tends to increase. During 2000--2007, Europe had the highest reduction rates for both household chores and economic work at all hour thresholds. We observe reductions in child labor in both work types before 2007 in all regions and almost all hour thresholds. The only exceptions occur in Sub-Saharan Africa at hour 35 and 42; with negative ARR point estimates, child labor increased, although the uncertainty intervals included zero, at these hour thresholds. Before 2007, the rates of reduction in child labor for household chores and economic work were strongly and positively correlated. Except for Middle East and North Africa, correlations range from 0.79 to 0.88, indicating a consistent widespread reduction in most regions.

\paragraph{Dynamic pattern of child labor change and a slowdown in reduction since 2007}
Child labor trends have been more diverse and non-monotonic since 2007, while reductions have been weaker across regions, hour thresholds, and work types. First, most absolute ARR point estimates moved closer to zero for both work types, predominantly from the positive side, indicating that the pace of reduction slowed or stalled during 2007--2025 compared with during 2000--2007. Second, the dynamic patterns since 2007 are also marked by reversals and non-monotonic changes. In all regions, we observe increases (i.e., negative ARRs) in household chores at high hour thresholds and the reversal effect became stronger as the hour threshold rose. In economic work, however, these reversals occur more often at lower hours. Moreover, reversals in economic work are less systematically distributed across thresholds than those in household chores after 2007. Third, in contrast with the period prior 2007, correlations between work types are weaker and tend to be negative, while the only positive correlation is reported in Latin America and the Caribbean. The weakening of the correlation between the two work types reflects important diverging patterns after 2007: at high hours worked, household chores exhibited a pronounced shift from positive to negative ARR, whereas economic work showed only a milder decline.

\subsection{National patterns, changes between 2007 and 2025, and country profiles}
\begin{figure}[htbp]
\caption[Child labor proportion by country, age group 5--14, in 2007 and 2025, by selected weekly  minimum hours worked, for household chores]{\textbf{Child labor proportion by country, age group 5--14, in 2007 and 2025, by selected weekly  minimum hours worked, for household chores.}}
\includegraphics[width=\textwidth]{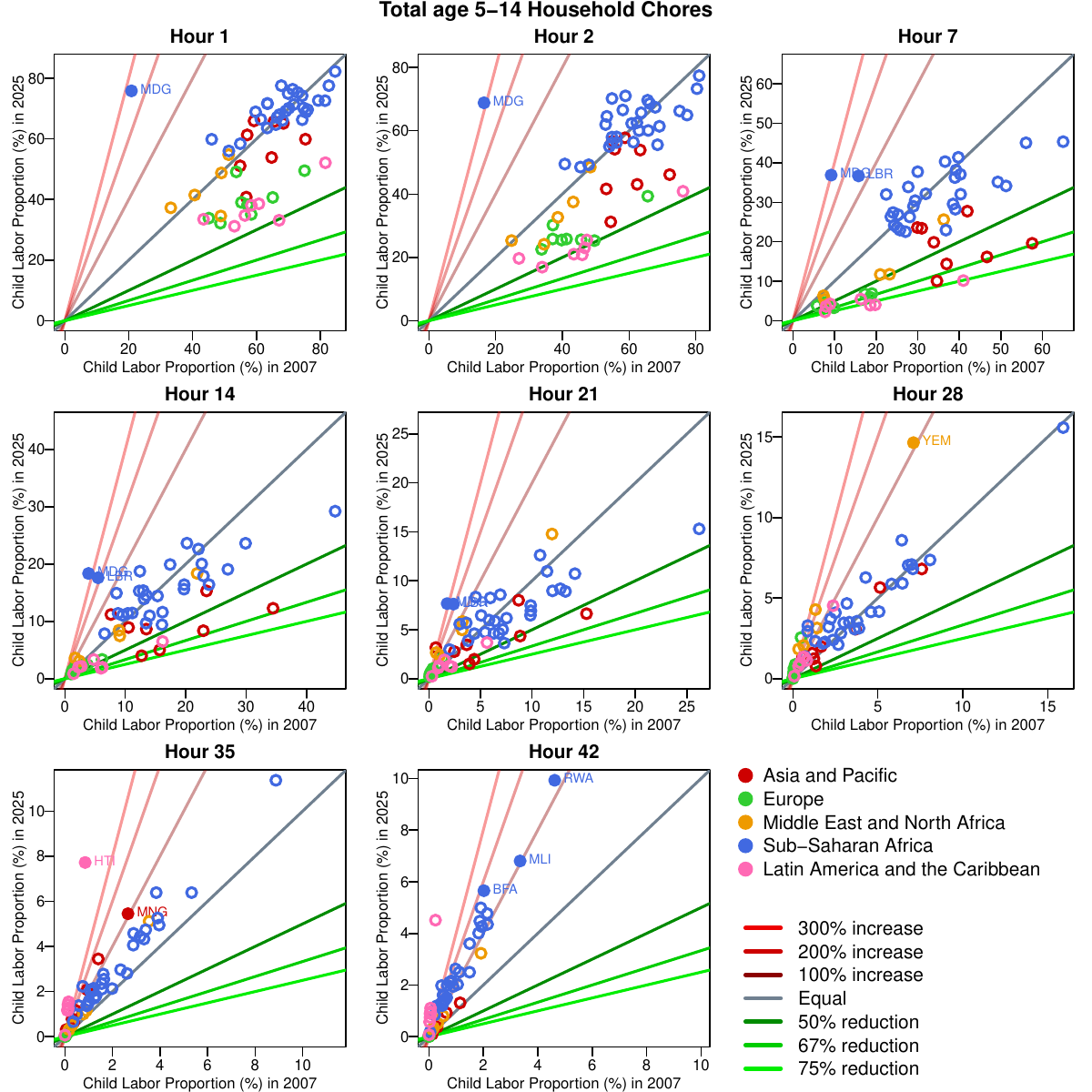}
\caption*{\footnotesize NOTE: We only report child labor results from countries with at least two observations in each panel. Country results are highlighted as solid dots and country codes are displayed for countries with an increase of more than 100 percent and child labor proportion of at least 5 percent in 2007 or 2025. BFA = Burkina Faso; HTI = Haiti; LBR = Liberia; MDG = Madagascar; MLI = Mali; MNG = Mongolia; RWA = Rwanda; YEM = Yemen.\\
SOURCE: Authors' own computations based on \ifanonymous\else CLD-INED \fi \citecld~.}
\label{fig_scatter_country_byhr}
\end{figure}

We further examine national child labor patterns after 2007, because the regional plots reveal slower reductions and changing patterns after 2007 in all regions for both work types. 
Figure~\ref{fig_scatter_country_byhr} compares country-level child labor proportions between 2007 and 2025 among countries with at least two observations. Points below the diagonal equality line indicate a decline, whereas points above it indicate an increase. Labeled countries identify cases with more than a 100 percent increase and a child labor prevalence of at least 5 percent in 2007 or 2025. However, these results do not reflect the reversals that occurred between these two years. Overall, the numbers of countries with outlying increases in child labor between 2007 and 2025 at any selected hour threshold are very similar for household chores and economic work (8 and 7 countries, respectively). However, there are fundamental differences in country distributions between the two work types. For household chores, outlying increases are much more concentrated within a specific group of countries at a given threshold (country codes are specified in Figure~\ref{fig_scatter_country_byhr} caption), with these increases spanning across all selected weekly-hour thresholds, and the majority of the identified cases are from Sub-Saharan Africa. In contrast, the extreme increases for economic work are identified only at lower thresholds (7 hours and below) but with a larger group of countries involved at each hour, with most cases located in Asia and Pacific.

\begin{figure}[htbp]
\caption*{\textbf{Figure~\ref{fig_scatter_country_byhr} (continued)}}
\includegraphics[width=\textwidth]{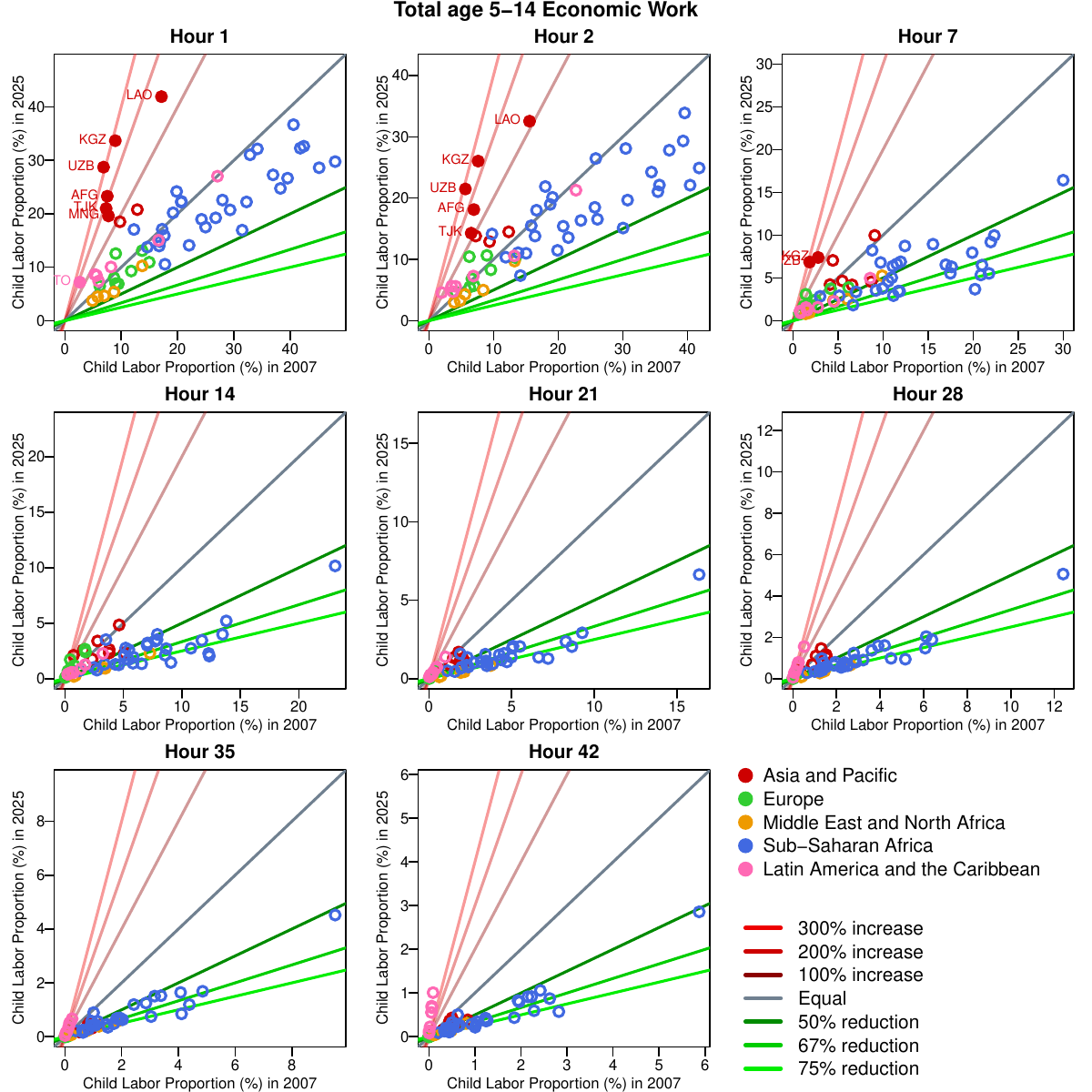}
\caption*{\footnotesize NOTE: AFG = Afghanistan; KGZ = Kyrgyzstan; LAO = Lao People's Democratic Republic; MNG = Mongolia; TJK = Tajikistan; TTO = Trinidad and Tobago; UZB = Uzbekistan.}
\end{figure}

\paragraph{Country profiles}
We describe three country cases corresponding to declining national trends in child labor (Nigeria) and increasing trends either in household chores (Madagascar) or economic work (Kyrgyzstan). Snapshots of the aforementioned country profiles are available in the Web Appendix \citeapp[p.~18--19]. 
\ifanonymous
\else
  An interactive three-dimensional version of these country-specific plots, with 360-degree views, can be accessed at \href{https://chaofengqing.github.io/chao_lab/files/surface_country_sexTotal_age_5_14.html}{here}:
\fi
Nigeria represents a typical profile: child labor prevalence in household chores is higher than that in economic work in all years and at all weekly-hour thresholds, and the rates of both work types decline over time and become less prevalent as the hour threshold increases.

We select Madagascar as the second example country because of its strong increase in household chores at lower-hour thresholds, up to the 28-hour threshold. Nonetheless, the household-chores surface remains elevated and continues to increase beyond the 28-hour threshold, largely driven by the sharp increase between the two observations from MICS 2000 and MICS 2018 in this country. 

Kyrgyzstan is the third example country because it shows an atypical increase in child labor in economic work at the 1-, 2-, and 7-hour thresholds. In Kyrgyzstan, the increase in economic work is concentrated at low thresholds, particularly one and two hours per week, rather than extending into more intensive workload. This unusual increase is in line with the data trend. Kyrgyzstan is a country with one of the highest levels of data coverage, with four MICS data points spanning 2005 to 2023.

\subsection{Sex-specific child labor}
In the previous parts of this section, we focus on results for the combined population of girls and boys, namely the total. In the Web Appendix \citeapp[p.~10--17]~, we include all sex-specific results for girls and boys as supplementary figures. Most findings and implications described for the total population are also found in results for each sex. However, sex disparities in child labor differ across the two work types. In household chores, child labor among girls is, on average, 4.5 times that among boys across all regions, weekly-hour thresholds, and years. In contrast, for economic work, the prevalence among girls is, on average, 70 percent of that among boys across all regions, weekly-hour thresholds, and years. For household chores, the average of the ARR median estimates for 2007--2025 was -1.9 percent for girls and −0.3 percent for boys. Therefore, on average, participation in household chores increased during 2007--2025 for both sexes, with a faster annual increase among girls.

\section{Discussion}\label{sec_discussion}

In this article, we have reassessed the conventional boundaries of child labor and derived time trends across world regions between 2000 and 2025 for children aged 5--14 years. Based on indicators harmonized within the \ifanonymous\else CLD-INED \fi Database, our contribution departs from existing practices in two important ways. First, we have put household chores and economic activities performed by children on the same analytical footing. In this way, we avoid making the \textit{a priori} assumption that household chores are necessarily less harmful. Second, we have estimated the prevalence of these activities across the full spectrum of weekly hours worked, from 1 to 43 hours at each hourly threshold. This approach contrasts with common practices in both international monitoring and research, which rely on a limited set of minimum hour thresholds (e.g., 1 or 14 hours per week) and either exclude household chores altogether or apply higher thresholds to them (e.g., 21 hours per week for comparable age groups).

By reassessing child labor measurement in this way, we have revealed otherwise invisible patterns. First, we have shown that household chores are substantially more prevalent than economic work in all regions, across most of the hour thresholds examined. Excluding household chores or counting them only above specific thresholds conceals much of child labor, particularly among girls, who account for most children engaged in household chores. Second, examining the full distribution of hours reveals substantial variation in child labor intensity. In that respect, household chores and economic work differ drastically in prevalence across weekly hours: household chores remain substantially more prevalent at higher hours worked. Third, child labor trends are sensitive to hour distributions: trends among children working relatively few hours differ substantially from those among children facing heavier workloads. Conventional discrete hour thresholds miss that heterogeneity, providing only a partial account of change over time. In particular, conventional indicators fail to capture increases in the number of children working long hours. Fourth, this approach allowed us to identify a temporal break: progress in reducing child labor slowed substantially after about 2007, with stalls and reversals in several regions, particularly sub-Saharan Africa and particularly for children working longer hours. Rather than a uniform long-run decline, the evidence indicates an initial rapid decline followed by weaker progress and, in some settings, deterioration. Finally, decline rates differ markedly between household chores and economic activities. Although both declined at broadly similar rates before 2007, their trajectories then diverged. Since 2007, the decline in household chores slowed and reversed at higher hours in all regions; the slowdown was much milder for economic activities, with reversals at higher hours in only a few regions. 

These findings show that the observed trajectory of child labor depends crucially on what is classified as work and where hour thresholds are imposed. In this study, we have shown that monitoring across work types and the full spectrum of hours provides a better picture of the burden of child labor. Compared to conventional indicators, this approach can better guide public policies by identifying vulnerable children working high numbers of hours. It also provides a strong empirical foundation for cross-national studies aiming to understand the causes and consequences of child labor, by offering indicators that more accurately reflect the scope of this phenomenon. So far, most of these studies have used conventional indicators focused on economic activities and/or arbitrary thresholds of hours worked \citep{edmonds2006, fares2007, saadlessler2010, fors2014, putnick2016, thevenon2019, mezacordero2025}. Future studies should thus assess the sensitivity of their findings to variations in child labor prevalence across the full spectrum of hours worked and across different types of work.

Several causes may help explain the slowdown in the decline of child labor observed after 2007. One potential cause is the global economic crisis of 2008. The 2008 food-price inflation had particularly severe consequences for poor households worldwide \citep{kane2009economic}. Economic shocks may reduce household income and may lead families to reconsider how they allocate children's time to productive activities \citep{kane2009economic, koseleci2009child}. Moreover, the international crisis of 2008 was also the beginning of a prolonged period of weak economic outcomes reaching the COVID-19 outbreak, particularly in developing economies \citep{dieppe2021}. Evidence from the COVID-19 crisis points to similar mechanisms and impacts on child labor \citep{ilo2020covid, mohammed2023}, but also to a potential decline in children's involvement in economic activity due to lockdowns and declining demand in certain sectors \citep{ilo2020}. An alternative, though potentially complementary, explanation is that as child labor declines, the shrinking child workforce becomes increasingly concentrated in particularly vulnerable populations that overall poverty-reduction gains fail to reach. Persistent inequalities and differential investments in children's education can generate ``child labor traps'' for children of poorer households, even as average economic conditions improve \citep{sarkar2016}. Such persistence could contribute to a progressive slowdown, or even a deterioration, in child labor.

Poverty and economic conditions, however, are not the only determinants of child labor patterns. On one hand, the neoclassical approach emphasizes the rational choices and cost-benefit calculations that families make when allocating children's time among work, schooling, and other activities \citep{Edmonds2007ChildLabor}. In this framework, \cite{kane2009economic} insists on the role of the ``behavioral context'' in explaining differences in child labor among families with similar economic backgrounds. On the other hand, economic anthropologists have brought to light the importance of cultural roles within the family context of work, particularly the traditional flow of wealth from juniors to seniors and gender-based hierarchies \citep{nieuwenhuys1996}.

While these contexts are critical for understanding child labor, our data indicate that a post-2007 slowdown occurred across all world regions. Although the magnitude of this slowdown varies geographically, this broad temporal concurrence aligns with the influence of potential adverse global factors. Against this backdrop, our findings highlight the key role of household chores. While chores constitute the main productive activity in our measures, they appear to be an important buffer under adverse conditions, responding more strongly than economic work, particularly at high hours worked. A 1999 study of 18 Latin American and Caribbean countries, reported by \cite{kane2009economic}, showed that macroeconomic shocks led girls to replace their mothers in household chores when their mothers entered the labor force to raise family income. Therefore, the global evidence presented here aligns with the anthropologists' claim that household chores are the primary means by which children contribute to the subsistence of families, and as such, can be extremely exploitative. Research has shown that under the rising pressures of a competitive economy, children's contribution to domestic tasks was instrumental to the survival of households that relied on adult subsistence wages \citep{nieuwenhuys2005, jacquemin2016}.

Nonetheless, household chores remain largely invisible in both economic statistics (e.g., GDP) and child labor statistics. This echoes longstanding feminist claims that women's contributions to the economic life of households have been undervalued through gender ideology \citep{nieuwenhuys1996, levison2007}. Anthropologists have shown, in the case of child labor, how ideologies of gender and age interact to constrain young girls (but also boys to a lesser extent) to perform unrecognized domestic work. Drawing on this, the \ifanonymous\else CLD-INED \fi Database \citecld~ puts household chores and economic activities on an equal analytical footing and does not attempt to define a priori what intensities of work are acceptable or unacceptable. By showing the full scope of children's household activities, this approach is better able to reveal how children contribute to wealth production and how work activities may affect their well-being.

Our study's limitations are related primarily to data scarcity and quality. First, \ifanonymous\else CLD-INED \fi does not include additional survey data used by the ILO in its global estimates and SDG monitoring beyond the publicly available DHS and MICS. For example, world estimates published by the ILO and UNICEF for the year 2020 were based on 38 MICS and DHS surveys and 38 other socioeconomic surveys in low- and middle-income countries requiring bilateral agreements with national statistical offices \citep{ilo2020methodology}. For the 2024 estimates, only 22 MICS and DHS surveys were used, compared with 63 other survey types \citep{ilo2024methodology}. However, to our knowledge, the comparability of these other surveys is not publicly documented.
Second, child labor estimates are also affected by the data collection process. Several studies have shown that many factors can determine the completeness of child labor reporting, notably the type of respondents and the nature of the questionnaire. For example, recent studies aimed to overcome the difficulty parents face in reporting child labor due to social desirability bias, using indirect questions or direct observation during harvest. Results showed that estimates obtained with conventional questionnaires could underestimate the prevalence of economic work by a factor of two \citep{Jouvin2024,LichandWolf2025}. In this context, including children in the interview process is a challenge that calls for further research \citep{levison2007, ICI2026}. \cite{Levisonetal2007}  have further shown that the usual question based on work activities during the last week tended to miss intermittent work throughout the year. They found that using four reference weeks could double the prevalence of economic work. In addition, other studies have established that more detailed modules with specific questions on work activities tend to improve estimates \citep{Dayioglu2012, Bardasi2011}. It is therefore possible that the increase in the number of questions in the MICS modules from 2012 onward has contributed to the slowdowns and reversals observed in the time trends of both household chores and economic work. Third, the pattern change before and after 2007 may be partially affected by lower data coverage with less informative data for the period after 2020. Regional and national trends are consequently affected by the availability of recent data points.

Future work is now in better position to pursue two lines of inquiry: filling data gaps and improving database transparency; and making previously published methods reproducible for comparison with our study. We call for better access to the data used in ILO and UNICEF global estimates, because varying data coverage may contribute to differing regional patterns. For example, rising trends in economic work in Asia and Pacific, and in Latin America and the Caribbean at the 1-hour threshold, are not observed in the ILO and UNICEF reports \citep{ilo2020, ilo2024}. These increases correspond to a specific subset of countries identified in our study. In sub-Saharan Africa, where we have the largest number of surveys, a strong reversal in economic work is observed, as in the ILO and UNICEF reports, but with different timing. Our estimated trend peaks around 2015, whereas the ILO and UNICEF estimates indicate an increase between 2016 and 2020, followed by a decline thereafter. The ILO and UNICEF do not attribute this 2020 peak to the COVID-19 crisis because of its earlier timing and the absence of subsequent observable effects \citep{ilo2024methodology}. More generally, the ILO and UNICEF reports do not identify a slowdown in child labor since 2007, whereas our estimates do.

Differences in the surveys used and child labor definitions are, however, unlikely to be the only sources of these divergent time trends. Important methodological differences may also result in assumption-specific estimates \citep{ilo2020methodology, ilo2024methodology}. Two issues need to be further investigated. First, the ILO and UNICEF produce estimates for a single reference year but draw on surveys conducted in different years. Survey timing is considered by selecting the most recent suitable survey available for each country. Observed rates are then assumed to remain constant between the survey year and the reference year up to six years for the 2020 estimates. This delay could explain timing differences between their estimates and ours, since our method considers the precise timing of each survey. Second, the ILO and UNICEF produce regional estimates based on a complete set of country-level estimates, including modeled estimates for countries without survey data. These imputed national estimates are produced using covariates to model child labor prevalence. While this econometric method is not currently reproducible using publicly available documentation, further work should investigate its sensitivity and compare it with our data-driven approach. 

Finally, the next step the \ifanonymous\else CLD-INED \fi project entails incorporating additional available variables and finer levels of disaggregation, including single years of age, geographic subareas, or hazardous work. Since this article has demonstrated the importance of considering the distributional dimension of child labor, the project will also seek to foster research that goes beyond average prevalence by examining indicators of inequality, thereby shifting the focus of a literature that has so far largely privileged central tendencies.

\section*{Acknowledgments}
This paper benefited from comments provided by participants at the 2026 Annual Meeting of the Population Association of America and the 2026 European Population Conference. We are grateful to the DHS Program and UNICEF for making the very informative DHS and MICS data freely available to registered users.

\subsection*{Data Availability Statement}
\ifanonymous
\else
 Data used in the paper are available at our project \href{https://child-labor.site.ined.fr/en/}{website}. Details of data sources, measure construction, validation exercise, sensitivity analyses, and supplementary figures for total and sex-specific results are provided in the Web Appendix \citeapp~ with DOI:\href{https://doi.org/10.6084/m9.figshare.35131159}{10.6084/m9.figshare.35131159}.
\fi

\vspace{0.2cm}
\par\noindent\rule{\textwidth}{0.3pt}\vspace{-0.2cm}

\begin{multicols}{2}
\printpostnotes
\end{multicols}

\footnotesize
\bibliography{child}

@misc{child_labor_site_anon,
	title = {{Child Labour Database}},
    note   = {Website redacted, Accessed 9 Jun 2026.},
	author = {{Authors are anonymized}},
	year = {2026}
}

@misc{child_labor_site,
	title = {{Child Labour Database}},
	author = {{CLD--INED}},
	year = {2026},
    note   = {\url{https://child-labour.site.ined.fr/en}, Accessed 9 Jun 2026.},
}

@misc{chao2026childlabor_app_anon,
  author = "{Authors are anonymized}",
  title = {Web Appendix for Expanding the Boundaries of Child Labor: New Trends Across World Regions, 2000--2025},
  howpublished = {figshare},
  year = 2026,
  note = {DOI is not showing for now.}
  }

@misc{chao2026childlabor_app,
  author = {Fengqing Chao and Estelle Lauri\`ere and Weichu Zhao and Yichang Shi and Andrea Verhulst-Georgoulis},
  title = {Web Appendix for Expanding the Boundaries of Child Labor: New Trends Across World Regions, 2000--2025},
  howpublished = {figshare},
  year = {2026},
  url = {https://doi.org/10.6084/m9.figshare.35131159}
}

@inproceedings{levison2025hazardous,
  author    = {Levison, Deborah and DeGraff, Deborah S. and Bolgrien, Anna},
  title     = {Child Labor and School Enrollment Statistics using {MICS}: Work and Hazardous Work Estimates for 47 Low- and Middle-Income Countries},
  booktitle = {30th International Population Conference (IPC2025)},
  year      = {2025},
  address   = {Brisbane, Australia},
  month     = jul,
  url       = {https://ipc2025.popconf.org/abstracts/250626},
  note      = {Conference paper}
}

@techreport{edmonds2009,
  author      = {Edmonds, Eric V.},
  title       = {Defining Child Labour: A Review of the Definitions of Child Labour in Policy Research},
  institution = {International Labour Organization},
  year        = {2009},
  address     = {Geneva},
  isbn        = {978-92-2-121863-0}
}

@article{putnick2016,
  author  = {Putnick, Diane L. and Bornstein, Marc H.},
  title   = {Girls' and Boys' Labor and Household Chores in Low- and Middle-Income Countries},
  journal = {Monographs of the Society for Research in Child Development},
  year    = {2016},
  volume  = {81},
  number  = {1},
  pages   = {104--122},
  doi     = {10.1111/mono.12228}
}

@article{edmonds2006,
  author  = {Edmonds, Eric V. and Pavcnik, Nina},
  title   = {International Trade and Child Labor: Cross-Country Evidence},
  journal = {Journal of International Economics},
  year    = {2006},
  volume  = {68},
  number  = {1},
  pages   = {115--140},
  doi     = {10.1016/j.jinteco.2005.01.003}
}

@article{mezacordero2025,
  author  = {Meza-Cordero, Jaime A. and Silva, Samuel},
  title   = {{Cross-Country Analysis of Children that Work: Commonalities and Differences Across Costa Rica, Ecuador, Malawi, Rwanda, India, Nepal, and the Philippines}},
  journal = {Child Indicators Research},
  year    = {2025},
  volume  = {18},
  number  = {6},
  pages   = {2351--2376},
  doi     = {10.1007/s12187-025-10241-x}
}

@article{fors2014,
  author  = {Fors, Heather Congdon},
  title   = {Social Globalization and Child Labor: A Cross-Country Analysis},
  journal = {The Developing Economies},
  year    = {2014},
  volume  = {52},
  number  = {2},
  pages   = {125--153},
  doi     = {10.1111/deve.12041}
}

@article{saadlessler2010,
  author  = {Saad-Lessler, Joelle},
  title   = {A Cross-National Study of Child Labor and Its Determinants},
  journal = {The Journal of Developing Areas},
  year    = {2010},
  volume  = {44},
  number  = {1},
  pages   = {325--344},
  doi     = {10.1353/jda.0.0074}
}

@techreport{fares2007,
  author      = {Fares, Jean and Raju, Dhushyanth},
  title       = {Child Labor Across the Developing World: Patterns and Correlations},
  institution = {The World Bank},
  year        = {2007},
  number      = {4119},
  type        = {Policy Research Working Paper}
}

@techreport{ICI2026,
  author      = {Lefoll, E. and Asiedu, E. and Günther, I.},
  title       = {How Survey Design Shapes Child Labour Estimates: Key Takeaways and Practical Implications},
  institution = {International Cocoa Initiative},
  year        = {2026},
  month       = apr,
  url         = {https://www.cocoainitiative.org/knowledge-hub/resources/how-survey-design-shapes-child-labour-estimates}
}

@article{Jouvin2024,
  author  = {Jouvin, Marine},
  title   = {{Addressing Social Desirability Bias When Measuring Child Labor Use: An Application to Cocoa Farms in C{\^o}te d'Ivoire}},
  journal = {The World Bank Economic Review},
  year    = {2024},
  volume  = {38},
  number  = {3},
  pages   = {625--646},
  doi     = {10.1093/wber/lhad030}
}

@article{LichandWolf2025,
  author  = {Lichand, Guilherme and Wolf, Sharon},
  title   = {Measuring Child Labor: The Who's, the Where's, the When's, and the Why's},
  journal = {PLOS ONE},
  year    = {2025},
  volume  = {20},
  number  = {6},
  pages   = {e0322987},
  doi     = {10.1371/journal.pone.0322987}
}

@techreport{Dayioglu2012,
  author      = {Day{\i}o{\u{g}}lu, Meltem},
  title       = {{How Sensitive Are Estimates of Working Children and Child Labour to Definitions? A Comparative Analysis}},
  institution = {UNICEF, Statistics and Monitoring Section, Division of Policy and Strategy},
  series      = {MICS Methodological Papers},
  number      = {1},
  address     = {New York},
  year        = {2012},
  month       = {Dec},
  note         = {\url{https://data.unicef.org/wp-content/uploads/2015/12/Child_Labour_Paper_No.1_FINAL_162.pdf}. Accessed 29 Oct 2026.}
}

@article{Levisonetal2007,
  author  = {Levison, Deborah and Hoek, Jasper and Lam, David and Duryea, Suzanne},
  title   = {Intermittent Child Employment and Its Implications for Estimates of Child Labour},
  journal = {International Labour Review},
  year    = {2007},
  volume  = {146},
  number  = {3--4},
  pages   = {217--251},
  doi     = {10.1111/j.1564-913X.2007.00014.x}
}

@article{Bardasi2011,
  author  = {Bardasi, Elena and Beegle, Kathleen and Dillon, Andrew and Serneels, Pieter},
  title   = "{Do Labor Statistics Depend on How and to Whom the Questions Are Asked? Results from a Survey Experiment in Tanzania}",
  journal = {The World Bank Economic Review},
  year    = {2011},
  volume  = {25},
  number  = {3},
  pages   = {418--447},
  doi     = {10.1093/wber/lhr022}
}

@book{ilo2024methodology,
  address   = {Geneva and New York},
  title     = {Methodology of the 2024 {ILO-UNICEF} Global Estimates of Child Labour},
  author    = {{ILO and UNICEF}},
  year      = {2025},
  publisher = {ILO and UNICEF},
  isbn      = {978-92-2-042237-3},
  doi       = {10.54394/PADV1388}
}

@book{ilo2024,
  address   = {Geneva and New York},
  title     = {Child Labour: Global Estimates 2024, Trends and the Road Forward},
  author    = {{ILO and UNICEF}},
  year      = {2025},
  publisher = {ILO and UNICEF},
  doi       = {10.54394/HGQM8706},
  url       = {https://www.ilo.org/publications/major-publications/child-labour-global-estimates-2024-trends-and-road-forward},
  note      = {Accessed 27 Jul 2026}
}

@book{ilo2020methodology,
  address   = {Geneva and New York},
  title     = {Methodology of the 2020 {ILO-UNICEF} Global Estimates of Child Labour},
  author    = {{ILO and UNICEF}},
  year      = {2021},
  publisher = {ILO and UNICEF}
}

@book{ilo2020,
  address   = {Geneva and New York},
  title     = {Child Labour: Global Estimates 2020, Trends and the Road Forward},
  author    = {{ILO and UNICEF}},
  year      = {2021},
  publisher = {ILO and UNICEF}
}

@book{dieppe2021,
  editor    = {Dieppe, Alistair},
  title     = {Global Productivity: Trends, Drivers, and Policies},
  year      = {2021},
  publisher = {World Bank},
  address   = {Washington, DC},
  doi       = {10.1596/978-1-4648-1608-6}
}

@article{sarkar2016,
  author  = {Sarkar, Jayanta and Sarkar, Dipanwita},
  title   = {Why Does Child Labor Persist with Declining Poverty?},
  journal = {Economic Inquiry},
  year    = {2016},
  volume  = {54},
  number  = {1},
  pages   = {139--158},
  doi     = {10.1111/ecin.12234}
}

@techreport{thevenon2019,
  author      = {Th{\'e}venon, Olivier and Edmonds, Eric},
  title       = {Child Labour: Causes, Consequences and Policies to Tackle It},
  institution = {OECD Publishing},
  series      = {OECD Social, Employment and Migration Working Papers},
  number      = {235},
  address     = {Paris},
  year        = {2019},
  doi         = {10.1787/f6883e26-en}
}

@techreport{ilo2020covid,
  author      = {{ILO and UNICEF}},
  title       = {{COVID-19} and Child Labour: A Time of Crisis, a Time to Act},
  institution = {International Labour Organization and UNICEF},
  address     = {Geneva and New York},
  year        = {2020}
}

@article{mohammed2023,
  author  = {Mohammed, Abdul-Rahim},
  title   = {Children's Lives in an Era of School Closures: Exploring the Implications of {COVID-19} for Child Labour in Ghana},
  journal = {Children \& Society},
  year    = {2023},
  volume  = {37},
  number  = {1},
  pages   = {91--106},
  doi     = {10.1111/chso.12611}
}

@article{nieuwenhuys1996,
  author  = {Nieuwenhuys, Olga},
  title   = {The Paradox of Child Labor and Anthropology},
  journal = {Annual Review of Anthropology},
  year    = {1996},
  volume  = {25},
  pages   = {237--251},
  doi     = {10.1146/annurev.anthro.25.1.237}
}

@incollection{nieuwenhuys2005,
  author    = {Nieuwenhuys, Olga},
  title     = {The Wealth of Children: Reconsidering the Child Labour Debate},
  booktitle = {Studies in Modern Childhood: Society, Agency, Culture},
  editor    = {Qvortrup, Jens},
  publisher = {Palgrave Macmillan},
  address   = {Basingstoke},
  year      = {2005},
  pages     = {167--183},
  doi       = {10.1057/9780230504929_10},
  isbn      = {978-1-349-51982-8}
}

@article{koseleci2009child,
  title={Child labour and the global financial crisis: An issues paper},
  author={Koseleci, Nihan and Rosati, Furio C},
  journal={Understanding Children’s Work Programme Working Paper},
  year={2009}
}

@article{kane2009economic,
  title={What the economic crisis means for child labour},
  author={Kane, June},
  journal={Global social policy},
  volume={9},
  number={1\_suppl},
  pages={175--196},
  year={2009},
  publisher={SAGE Publications Sage UK: London, England}
}

@book{UNsdg2015,
    author = "{UN}",
    year = 2015,
    title = "Transforming our world: The 2030 agenda for sustainable development (A/RES/70/1)",
    note = {Available at \url{https://sustainabledevelopment.un.org/post2015/transformingourworld/publication}. Accessed 14 Aug 2025.}
}

@book{UNWPP2024,
    author = "{UN, DESA}",
    city = "New York",
    year = 2024,
    title = "{W}orld {P}opulation {P}rospects: {T}he 2024 {R}evision",
    note = {Available at \url{https://population.un.org/wpp/}. Accessed 9 June 2026.}
}

@Article{inla,
    author = {H{\aa}vard Rue and Sara Martino and Nicholas Chopin},
    title = {Approximate {Bayesian} Inference for Latent {Gaussian} Models Using Integrated Nested {Laplace} Approximations (with discussion).},
    journal = {Journal of the Royal Statistical Society B},
    year = {2009},
    volume = {71},
    pages = {319--392}
  }

@misc{bolgrien2024ipums,
  author       = {Anna Bolgrien and Elizabeth Heger Boyle and Matthew Sobek and Miriam King},
  title        = {{IPUMS MICS Data Harmonization Code. Version 1.2 [Stata syntax]}},
  year         = {2024},
  howpublished = {IPUMS: Minneapolis, MN},
  note         = {\url{https://doi.org/10.18128/D082.V1.2}}
}

@misc{ICLS2018,
  author = {{ILO}},
  title = {{Resolution to amend the 18th ICLS Resolution concerning statistics of child labour}},
  year = {2018},
  howpublished = {\url{https://www.ilo.org/resource/conference-paper/resolution-amend-18th-icls-resolution-concerning-statistics-child-labour}},
  note = {20th International Conference of Labour Statisticians, 10--19 October 2018}
}

@incollection{Edmonds2007ChildLabor,
  author    = {Edmonds, Eric V.},
  title     = {Child Labor},
  booktitle = {Handbook of Development Economics},
  editor    = {Schultz, T. Paul and Strauss, John A.},
  publisher = {Elsevier},
  year      = {2007},
  volume     = {4},
  chapter    = {57},
  pages      = {3607--3709},
  doi        = {10.1016/S1573-4471(07)04057-0},
  issn       = {1573-4471}
}

@article{verhulstgeorgoulis2026,
  title = {Child labour affects 138 million children worldwide -- and far more counting domestic work},
  author = {Andrea Verhulst-Georgoulis and Estelle Lauri\`ere and Fengqing Chao},
  journal = {Population and Societies},
  volume = {641},
  number = {2},
  pages = {1--4},
  year = {2026},
  DOI = {10.3917/popsoc.641.0001}
}

@incollection{levison2007,
  author = {Levison, Deborah},
  title = {A feminist economist's approach to children's work},
  booktitle = {Working to Be Someone: Theoretical Approaches and International Empirical Reports},
  editor = {Hungerland, B. and Liebel, M. and Wihstutz, A.},
  year = {2007}
}

@incollection{jacquemin2016,
  author = {Jacquemin, M{\'e}lanie and Schlemmer, Bernard},
  title = {``Travail des enfants'' : l'OIT et la question du genre},
  booktitle = {{\^E}tre fille ou gar{\c c}on : regards crois{\'e}s sur l'enfance et le genre},
  editor = {Jacquemin, M{\'e}lanie and Bonnet, Doris and Deprez, C. and Pilon, Marc and Pison, G.},
  publisher = {INED},
  address = {Paris},
  series = {Questions de Populations},
  pages = {65--84},
  year = {2016},
  isbn = {978-2-7332-1063-5}
}

@misc {unicef_mics2_household_questionnaire,
	title = {{MICS2 Household Questionnaire}},
    note   = { \url{https://mics.unicef.org/tools/MICS2}. Accessed 12 Jun 2026.},
	author = {{UNICEF}},
	year = {1999},
}

@misc{unicef_mics3_household_questionnaire,
	title = {{MICS3 Household Questionnaire}},
    note   = { \url{https://mics.ipums.org/mics/resources/enum_materials_pdf/survey_form_mics3_hh.pdf}. Accessed 10 Jun 2026.},
	author = {{UNICEF}},
	year = {2005},
}

@misc{unicef_mics4_household_questionnaire,
	title = {{MICS4 Household Questionnaire}},
    note   = { \url{https://mics.ipums.org/mics/resources/enum_materials_pdf/survey_form_mics4_hh.pdf}. Accessed 10 Jun 2026.},
	author = {{UNICEF}},
	year = {2012},
}

@misc{unicef_mics5_household_questionnaire,
	title = {{MICS5 Household Questionnaire}},
    note   = { \url{https://mics.ipums.org/mics/resources/enum_materials_pdf/survey_form_mics5_hh.pdf}. Accessed 10 Jun 2026.},
	author = {{UNICEF}},
	year = {2013},
}

@misc {unicef_mics6_household_questionnaire,
	title = {{MICS6 Household Questionnaire}},
    note   = { \url{https://mics.ipums.org/mics/resources/enum_materials_pdf/survey_form_mics6_hh.pdf}. Accessed 10 Jun 2026.},
	author = {{UNICEF}},
	year = {2016},
}

@misc{ilo2022modelquestionnaire,
  author       = {{ILO}},
  title        = {{Child Labour Modular Surveys: Model Questionnaire}},
  institution  = {International Labour Organization},
  address      = {Geneva},
  year         = {2022},
  isbn         = {978-92-2-036929-6},
  note         = {FUNDAMENTALS Programme publication, \url{https://www.ilo.org/resource/other/model-questionnaire-child-labour-modular-surveys}. Accessed 27 Jul 2026.}
}

@article{bolgrien2025harmonized,
  author  = {Bolgrien, Anna and Hancioglu, Attila and
             King, Miriam and Boyle, Elizabeth Heger},
  title   = {Harmonized Data from Household Surveys on
             the Status and Well-being of Children,
             Adolescents, and Their Families:
             {MICS} and {IPUMS MICS}},
  journal = {Population},
  year    = {2025},
  volume  = {80},
  number  = {1},
  pages   = {67--78},
  doi     = {10.3917/popu.2501.0069},
  pmid    = {42266379},
  pmcid   = {PMC13246138},
  url     = {https://doi.org/10.3917/popu.2501.0069}
}

@misc{boyle2026ipums,
  author    = {Boyle, Elizabeth Heger and King, Miriam and
               Bolgrien, Anna and Kristiansen, Devon},
  title     = {{IPUMS-Demographic and Health Surveys}:
               Version 12},
  year      = {2026},
  publisher = {IPUMS and ICF},
  note      = {Dataset},
  doi       = {10.18128/D080.V12},
  url       = {https://doi.org/10.18128/D080.V12}
}

\begin{appendices}
\section{MICS questionnaire}\label{app_mics_survey}

\begin{longtable}{p{1.5cm} p{12cm}}
\caption[MICS questionnaire items and question codes]{\textbf{MICS questionnaire items and question codes.}}
\label{tab_question_codes} \\
\caption*{\footnotesize SOURCE: MICS questionnaire rounds 2--6 \citep{unicef_mics2_household_questionnaire,
unicef_mics3_household_questionnaire,
unicef_mics4_household_questionnaire,
unicef_mics5_household_questionnaire,
unicef_mics6_household_questionnaire}.}\\

\hline
\textbf{Code} & \textbf{Question} \\
\hline
\endfirsthead

\multicolumn{2}{c}%
{{\tablename\ \thetable{} -- continued from previous page}} \\
\hline
\textbf{Code} & \textbf{Question} \\
\hline
\endhead

\hline
\multicolumn{2}{r}{{Continued on next page}} \\
\endfoot

\hline
\endlastfoot

\multicolumn{2}{l}{\textbf{Economic Work}} \\
E1 & Worked or helped on garden\footnote{
``Garden'' here does not refer to a small Western-style family garden. The actual question asked by the interviewer is ``Did (\textit{\textbf{name}}) do any work or help on (his/her) own or the household's plot, farm, food, garden or looked after animals? For example growing farm produce, harvesting, or feeding, grazing or milking animals?''} in past week \\
E2 & Helped in family business in past week \\
E3 & Produced or sold articles in past week \\
E4 & Engaged in any other activity for income in past week \\
E5 & Hours worked in past week \\
E6 & Worked in past week for someone outside the household \\
E7 & Other paid or unpaid work for family in past week \\
E8 & Hours worked in past week for someone outside the household \\
E9 & Worked in past year \\
E10 & Hours spent on working for family \\
\hline

\multicolumn{2}{l}{\textbf{Water and Wood}} \\
W1 & Fetched water in past week \\
W2 & Hours spent fetching water in past week \\
W3 & Collected firewood in past week \\
W4 & Hours spent collecting firewood in past week \\
W5 & Fetched water or collected wood \\
W6 & Number of hours spent fetching water or collecting wood \\
\hline

\multicolumn{2}{l}{\textbf{Hazardous Work}} \\
Z1 & Activities required working with dangerous tools or heavy machinery \\
Z2 & Activities required carrying heavy loads \\
Z3 & Exposed to dust, fumes, or gas \\
Z4 & Exposed to extreme temperatures or humidity \\
Z5 & Exposed to loud noise or vibration \\
Z6 & Required to work at heights \\
Z7 & Required to work with chemicals \\
Z8 & Exposed to other \\
\hline

\multicolumn{2}{l}{\textbf{Household Chores}} \\
H1 & Helped with household chores in past week \\
H2 & Household chores in past week: shopping \\
H3 & Household chores in past week: cooking \\
H4 & Household chores in past week: washing dishes or cleaning around the house \\
H5 & Household chores in past week: cooking or cleaning \\
H6 & Household chores in past week: washing clothes \\
H7 & Household chores in past week: caring for children \\
H8 & Household chores in past week: caring for old or sick \\
H9 & Household chores in past week: repairing equipment \\
H10 & Household chores in past week: other household tasks \\
H11 & Number of hours engaged in past week \\

\end{longtable}

\end{appendices}

\end{document}